\documentclass[11pt]{article}

\usepackage{amsmath}
\usepackage{amssymb}
\usepackage{slashed}
\usepackage{xcolor} 
\usepackage{graphicx}
\usepackage{makecell}

\usepackage{dcolumn} 
\usepackage{bm} 
\usepackage{epsfig}
\usepackage{epstopdf}
\usepackage{grffile}
\usepackage{color}
\usepackage{colordvi}
\usepackage{rotating}
\usepackage{lscape}
\usepackage{cite}
\usepackage{float}
\usepackage{hyperref}
\usepackage{multirow}
\usepackage{placeins}

\usepackage{subcaption}

\usepackage{multirow}
\usepackage{makecell}
\usepackage{tabularx}
\usepackage{booktabs}

\def\Re{{\cal R \mskip-4mu \lower.1ex \hbox{\it e}\,}}
\def\Im{{\cal I \mskip-5mu \lower.1ex \hbox{\it m}\,}}

\def\tev{\,{\ifmmode\mathrm {TeV}\else TeV\fi}}
\def\gev{\,{\ifmmode\mathrm {GeV}\else GeV\fi}}
\def\mev{\,{\ifmmode\mathrm {MeV}\else MeV\fi}}
\def\to{\rightarrow}

\begin{document}

\begin{center}

\vspace*{15mm}
\vspace{1cm}
{\Large \bf Prospects for Observing Rare
$t\bar{t}W^{+}W^{-}$ Production at the LHC }

\vspace{1cm}

{\bf Seyed Mohsen Etesami, Fatemeh Karghar }

 \vspace*{0.5cm}

{\small  School of Particles and Accelerators, Institute for Research in Fundamental Sciences (IPM) P.O. Box 19395-5531, Tehran, Iran } \\
\vspace*{.2cm}
\end{center}

\vspace*{10mm}

%
%
\begin{abstract}

The rare Standard Model (SM) $t\bar{t}W^{+}W^{-}$ production process provides an opportunity to probe the interplay between strong and electroweak interactions in the top-quark sector and is potentially sensitive to deviations from SM top-quark, gauge-boson, and Higgs-boson couplings. It also constitutes a background to rare SM measurements and searches for physics beyond the SM. We investigate the prospects for observing this process at the Large Hadron Collider (LHC), combining next-to-leading-order QCD cross-section calculations and generator-level kinematic studies with a simulation-based detector-level analysis. We consider same-sign dilepton, trilepton, and four-lepton final states with dedicated signal regions and simulation-based background estimation, including parametrized nonprompt-lepton suppression and electron charge-misidentification probabilities. A physics-motivated hierarchical ParticleNet architecture is developed to exploit the event topology through a multilevel representation incorporating intermediate $W$-boson and top-quark candidates. Using simulated samples at $\sqrt{s}=13$ and $13.6~\mathrm{TeV}$, the architecture outperforms boosted decision tree (BDT) and deep neural network (DNN) classifiers in expected discovery sensitivity, achieving a combined Run~2 and Run~3 statistical-only expected significance of $4.73\sigma$. It maintains its sensitivity advantage under background-normalization uncertainties across different correlation assumptions. An extrapolation to the High-Luminosity LHC at $\sqrt{s}=14~\mathrm{TeV}$ and an integrated luminosity of $3~\mathrm{ab}^{-1}$ yields a projected statistical-only expected significance of $13.1\sigma$. These results highlight the potential of combining dedicated analysis strategies with physics-motivated machine learning for the future observation of $t\bar{t}W^{+}W^{-}$ production at the LHC.

\end{abstract}

\newpage

\section{Introduction}
\label{sec:introduction}

The exploration of increasingly rare Standard
Model (SM) processes constitutes an important
part of the physics program at the Large Hadron
Collider (LHC). The increasing integrated luminosity, together
with advances in detector performance, object
reconstruction, and data analysis techniques,
has extended the experimental reach to processes
with cross sections as small as a few femtobarns
in inclusive or fiducial phase spaces.
Measurements of such processes provide
complementary tests of perturbative quantum
chromodynamics (QCD), electroweak interactions,
and higher-order SM predictions, while offering
opportunities to investigate physics beyond
the Standard Model (BSM).
Experimental measurements of top-quark pair
production in association with electroweak
gauge bosons or a Higgs boson, four-top-quark
production, electroweak diboson production,
and triboson production have extended the
exploration of the SM into increasingly rare
production regimes involving multiple heavy
particles~\cite{CMS_ttW_2023,ATLAS_ttW_2024,
CMS_ttZ_2020,CMS_ttH_2018,
CMS_4top_2023,ATLAS_4top_2023,
CMS_SSWW_2018,CMS_OSWW_2023,CMS_VVV_2020}.
In parallel, advances in higher-order QCD and
electroweak calculations have improved the
theoretical description of rare top-quark
production processes
~\cite{Frederix_ttW_2018,Broggio_ttV_2019,
Buonocore_ttW_2023}.

Among these processes, the associated production
of a top-quark pair with two oppositely charged
$W$ bosons, $pp\to t\bar{t}W^{+}W^{-}$,
represents a particularly rare production mode
arising from the interplay between strong and
electroweak interactions.
Theoretical predictions for this process have
been obtained at next-to-leading order (NLO)
in QCD~\cite{Maltoni:2015ena}.
The production amplitudes involve charged-current
and flavor-conserving neutral-current interactions
of the top quark, triple gauge-boson couplings,
and interactions involving the Higgs boson.
The process is therefore potentially sensitive
to deviations from the SM predictions for these
interactions, providing complementary opportunities
to probe new physics within the framework of
the Standard Model effective field theory
(SMEFT)~\cite{Maltoni:2019ew,Miralles:2022top,
Ellis:2018smeft}.
The subsequent decays of the heavy particles
give rise to a rich variety of experimental
signatures and kinematic correlations.
In particular, multilepton final states
accompanied by heavy-flavor jets, hadronic
activity, and missing transverse momentum
provide distinctive signatures for investigating
this process.
Establishing experimental sensitivity to
$t\bar{t}W^{+}W^{-}$ production would extend
the investigation of top-quark production in
association with electroweak gauge bosons to
higher particle multiplicities.

Beyond its intrinsic physics interest,
$t\bar{t}W^{+}W^{-}$ production contributes
to the backgrounds of measurements of other
rare SM processes, particularly four-top-quark
production and $t\bar{t}H$ production with
$H\to WW^{*}$
~\cite{Maltoni:2015ena,ATLAS_4top_2020}.
It can also contribute to the backgrounds of
searches for BSM physics in multilepton
and multijet final states.
Relevant examples include searches for
supersymmetric particles and vector-like
quarks producing multiple electroweak bosons
and heavy-flavor jets
~\cite{SUSY_ref,T53_ref,CMS_VLQ_2023}.
An improved understanding of this process
is therefore relevant both to the exploration
of the SM top-quark sector and to the
interpretation of searches for new physics.

The experimental investigation of
$t\bar{t}W^{+}W^{-}$ production is challenging
because of its small production cross section
and the presence of substantially more abundant
SM processes with similar experimental signatures.
In particular, top-quark pair production in
association with electroweak gauge bosons and
four-top-quark production constitute important
backgrounds in multilepton final states
~\cite{CMS_ttW_2023,ATLAS_ttW_2024,
CMS_ttZ_2020,CMS_4top_2023,ATLAS_4top_2023}.
The complexity of the signal topology, together
with the different background compositions
across multilepton final states, motivates
the development of dedicated event selections
and signal--background discrimination strategies.
In particular, exploiting the kinematic
relationships among reconstructed particles
and their possible parent particles offers
an opportunity to enhance the sensitivity
to this process.

Machine-learning techniques provide powerful
tools for exploiting high-dimensional
correlations among reconstructed physics
objects~\cite{ML_HEP_review,GNN_LHC_review}.
Conventional approaches, such as boosted
decision trees (BDTs) and deep neural
networks (DNNs), typically operate on
fixed-dimensional representations of collision
events constructed from reconstructed objects
and engineered kinematic observables.
Set-based and graph-based architectures,
in contrast, provide flexible frameworks
for learning correlations among objects
with variable multiplicities
~\cite{EnergyFlowNetworks,ParticleNet}.
ParticleNet~\cite{ParticleNet}, originally
developed for jet classification, represents
one such approach based on dynamic graph
convolutions and the EdgeConv operation
~\cite{DGCNN}.
Further developments have demonstrated the
potential of incorporating physics-motivated
pairwise interactions and physical symmetries
into neural-network architectures
~\cite{ParticleTransformer,LorentzNet}.
Recent developments in machine-learning-based
event reconstruction have also demonstrated
the potential of incorporating particle decay
structures, combinatorial assignments, and
intermediate particle representations into
machine-learning architectures
~\cite{SPANet,Topograph,HyPER}.
Motivated by the underlying decay topology
of the $t\bar{t}W^{+}W^{-}$ signal, we develop
a physics-motivated hierarchical ParticleNet
architecture that extends the conventional
object-level representation by incorporating
intermediate $W$-boson and top-quark candidates.
This multilevel representation enables the
classifier to exploit correlations among
reconstructed objects and composite particle
candidates for event-level signal--background
discrimination.

In this work, we investigate the prospects
for observing Standard Model
$t\bar{t}W^{+}W^{-}$ production at the LHC,
combining theoretical cross-section calculations
and generator-level kinematic studies with
a dedicated detector-level analysis.
Using simulated samples corresponding to
Run~2 and Run~3 collision conditions,
the study focuses on same-sign dilepton
(SS2L), trilepton (3L), and four-lepton (4L)
final states, combining dedicated signal-region
definitions, simulation-based background
estimation, and multivariate event classification.
The performance of the proposed hierarchical
ParticleNet architecture is evaluated against
conventional BDT and DNN classifiers in terms
of signal--background discrimination and
expected discovery sensitivity.
The dependence of the relative classifier
performance on background-normalization
uncertainties is investigated under alternative
nuisance-parameter correlation configurations.
The study is further extended to assess
the potential sensitivity at the
High-Luminosity LHC (HL-LHC).

The remainder of this paper is organized
as follows.
Section~\ref{sec:ttww} describes the
$t\bar{t}W^{+}W^{-}$ production process
and its cross sections and generator-level
kinematic properties.
Section~\ref{sec:simulation} presents
the Monte Carlo event generation and
detector simulation.
Section~\ref{sec:selection} describes
the physics object definitions, event selection,
and signal-region definitions.
Section~\ref{sec:backgrounds} discusses
the background estimation and the kinematic
properties of the selected events.
Section~\ref{sec:ml} presents the
machine-learning methodologies, classifier
performance, and expected discovery sensitivity,
including the investigation of background
uncertainties and the HL-LHC projection.
Finally, Section~\ref{sec:conclusion}
summarizes the main findings.

\section{The Standard Model \texorpdfstring{$t\bar tWW$}{ttWW} Process
  at the LHC}
\label{sec:ttww}

\begin{figure}[htbp]
    \centering
    \includegraphics[width=0.8\textwidth]{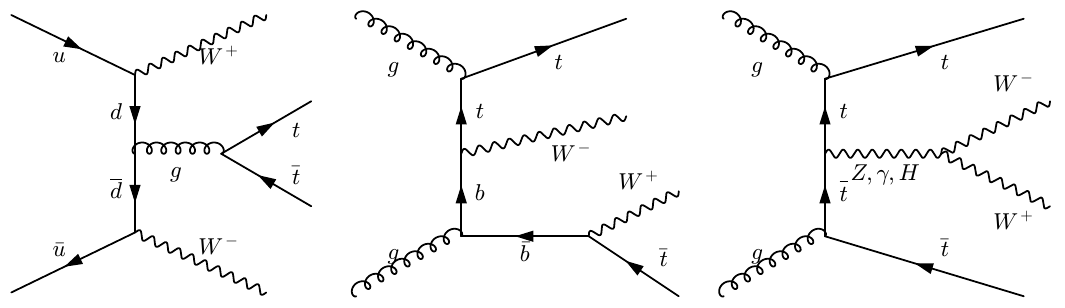}
    \caption{Representative leading-order Feynman diagrams
contributing to Standard Model
$t\bar{t}W^{+}W^{-}$ production.
The diagrams illustrate different
production topologies involving
quark-line $W$-boson emission,
heavy-quark interactions, and
intermediate electroweak bosons. Only selected contributions are shown.
}
    \label{fig:ttww_feynman}
  \end{figure}

The associated production of a top-quark pair with two charged weak
bosons, $pp \to t\bar{t}W^{+}W^{-}$, constitutes one of the rarest
top-associated production processes predicted by the Standard Model. At
hadron colliders, the process receives contributions from both strong and
electroweak interactions, resulting in a rich final-state topology
containing multiple heavy particles. Representative leading-order
Feynman diagrams are shown in Fig.~\ref{fig:ttww_feynman}.

At leading order, $t\bar{t}W^{+}W^{-}$
production proceeds through
quark--antiquark annihilation and
gluon--gluon fusion, with contributions
involving both QCD and electroweak
interactions.
The representative diagrams in
Fig.~\ref{fig:ttww_feynman}
illustrate different production topologies,
including $W$-boson emission from
initial-state quark lines, contributions
involving heavy-quark lines, and
electroweak-boson-mediated production
of the $W^{+}W^{-}$ pair.
These contributions demonstrate the
variety of interaction structures
underlying the process.

Consequently, the inclusive production rate
receives contributions from the different
partonic channels, with interference
between amplitudes contributing to
the same partonic subprocess, making the
$t\bar{t}W^{+}W^{-}$ process sensitive
to different sectors of the Standard Model.
The inclusive production cross section
for Standard Model
$t\bar{t}W^{+}W^{-}$ production
has been calculated at
next-to-leading order (NLO) in QCD in Ref.~\cite{Maltoni:2015ena}.
Higher-order QCD corrections modify
the predicted production rate and
generally reduce its dependence on
the renormalization and factorization
scales, improving the perturbative
stability of the prediction.
Table~\ref{tab:xsec_ttww} summarizes the inclusive LO and NLO production
cross sections evaluated in this work at center-of-mass energies of
$\sqrt{s}=13$, $13.6$, and $14$~TeV. The calculations follow the
theoretical framework of Ref.~\cite{Maltoni:2015ena}, employing the same
four-flavor scheme and dynamic renormalization and factorization scale
prescription. The corresponding Monte Carlo event generation uses an
identical setup, as described in
Section~\ref{sec:simulation}.

\begin{table}[ht]
\centering

\caption{
Inclusive leading-order (LO) and
next-to-leading-order (NLO) cross sections
for Standard Model $t\bar{t}W^{+}W^{-}$
production, calculated in this work at
$\sqrt{s}=13$, $13.6$, and $14$~TeV.
The quoted uncertainties correspond to
renormalization and factorization
scale variations.
}

\label{tab:xsec_ttww}

\begin{tabular}{lcc}
\hline
$\sqrt{s}$ (TeV) &
LO [fb] &
NLO [fb] \\
\hline

13 &
$10.78^{+38.3\%}_{-25.4\%}\,(\mathrm{scale})$ &
$11.82^{+8.1\%}_{-11.1\%}\,(\mathrm{scale})$
\\

13.6 &
$11.94^{+38.0\%}_{-25.3\%}\,(\mathrm{scale})$ &
$13.42^{+8.1\%}_{-11.1\%}\,(\mathrm{scale})$
\\

14 &
$13.16^{+37.7\%}_{-25.2\%}\,(\mathrm{scale})$ &
$14.56^{+8.3\%}_{-11.1\%}\,(\mathrm{scale})$
\\

\hline
\end{tabular}

\end{table}

The predicted cross section increases
with the center-of-mass energy,
rising from $11.82~\mathrm{fb}$ at
$13~\mathrm{TeV}$ to
$14.56~\mathrm{fb}$ at $14~\mathrm{TeV}$,
corresponding to an increase of
approximately $23\%$.
This behavior reflects the increased
partonic luminosity available for
producing the heavy final state
at higher collision energies. Following the decays of the top quark and
antiquark, the signal is characterized by
a final state containing four $W$ bosons
and a $b\bar{b}$ pair,
\begin{equation}
pp\to t\bar{t}W^{+}W^{-}
\to b\bar{b}W^{+}W^{+}W^{-}W^{-}.
\end{equation}

The observable event topology is determined by the decay modes of the
four $W$ bosons. Depending on the number of leptonic $W$ decays,
$t\bar{t}W^{+}W^{-}$ production gives rise to fully hadronic,
single-lepton, opposite-sign dilepton (OS2L), same-sign dilepton
(SS2L), trilepton (3L), and four-lepton (4L) final states.
Although the fully hadronic,
single-lepton, and opposite-sign
dilepton channels have larger
branching fractions, they face
substantial backgrounds from
Standard Model processes,
particularly inclusive
$t\bar{t}$ production.
The SS2L, 3L, and 4L final states
offer more distinctive experimental
signatures and substantially suppress
the dominant inclusive $t\bar{t}$
background, making them particularly
promising channels for investigating
the rare $t\bar{t}W^{+}W^{-}$ process.
Considering only prompt electrons and
muons from direct $W$-boson decays,
the branching fractions for final states
containing exactly two same-sign leptons
(SS2L), three leptons (3L), and
four leptons (4L) are approximately
$5.64\%$, $3.06\%$, and $0.21\%$,
respectively.
These estimates exclude secondary
electrons and muons from leptonic
$\tau$ decays, which are nevertheless
included in the simulated event samples
and considered in the detector-level
analysis.


\subsection{Generator-Level Kinematic Properties}
\label{subsec:ttww_generator_kinematics}

To characterize the kinematic properties of
Standard Model $t\bar{t}W^{+}W^{-}$ production,
we examine generator-level observables constructed
from the four-momenta of the top quarks and
$W$ bosons at $\sqrt{s}=13~\mathrm{TeV}$.
In addition to the production kinematics of
the $t\bar{t}W^{+}W^{-}$ system, we compare
the kinematic correlations within the
associated and top-decay $W$-boson pairs.

\begin{figure*}[!t]
\centering

\includegraphics[width=\textwidth]
{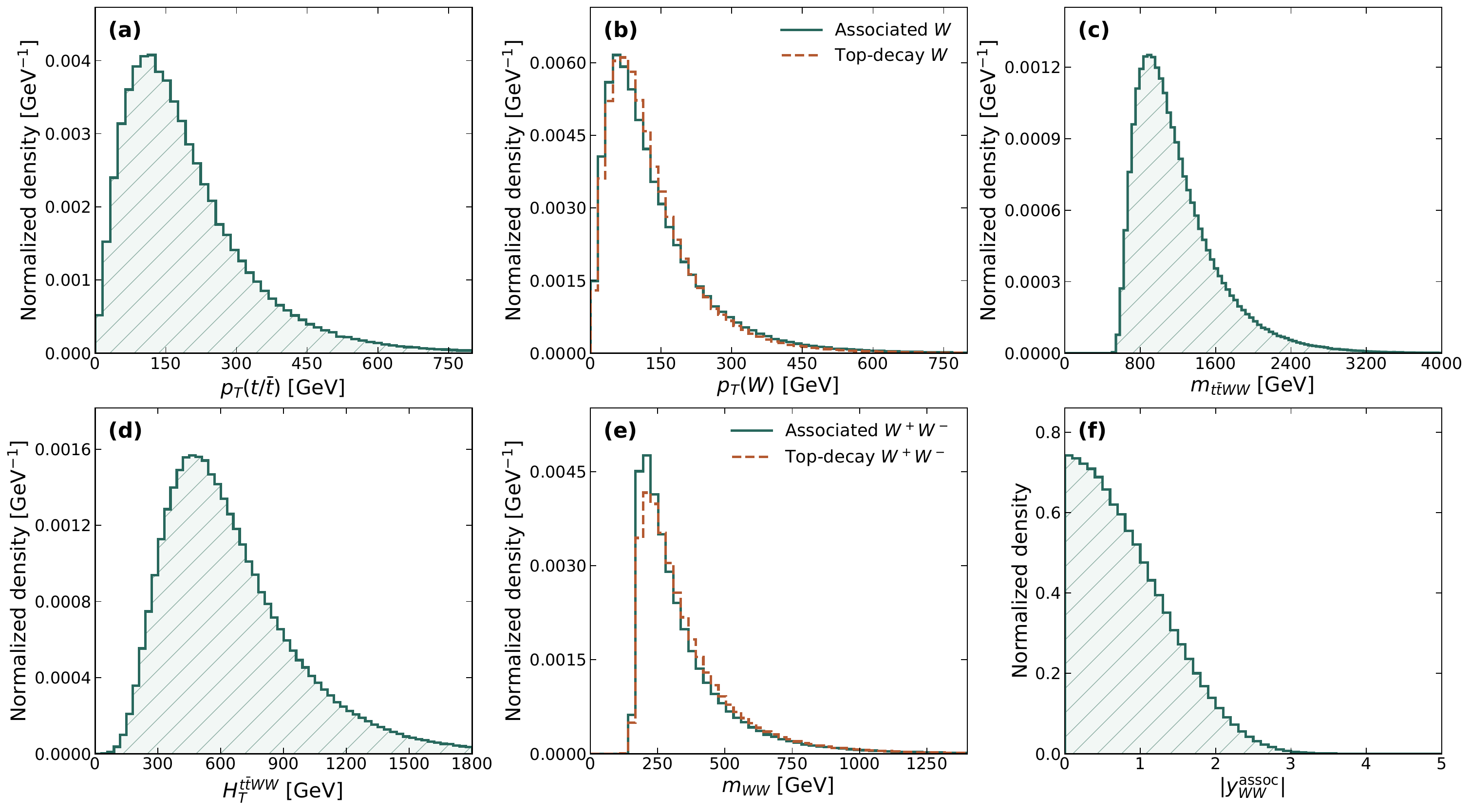}

\caption{
Normalized generator-level distributions for
$t\bar{t}W^{+}W^{-}$ production at
$\sqrt{s}=13~\mathrm{TeV}$:
(a) top-quark transverse momentum,
(b) $W$-boson transverse momentum,
(c) $t\bar{t}WW$ invariant mass,
(d) scalar sum of the transverse momenta
of the top quarks and associated $W$ bosons,
(e) $W$-boson pair invariant mass, and
(f) absolute rapidity of the associated
$W$-boson pair.
In panels (b) and (e), solid green and
dashed orange curves correspond to associated
and top-decay $W$ bosons, respectively.
}
\label{fig:ttww_production_dynamics}

\end{figure*}

Figure~\ref{fig:ttww_production_dynamics}
presents several generator-level distributions
characterizing $t\bar{t}W^{+}W^{-}$ production.
The transverse-momentum distributions of the
top quark and antiquark are shown in
Fig.~\ref{fig:ttww_production_dynamics}(a),
while Fig.~\ref{fig:ttww_production_dynamics}(b)
compares those of the associated and top-decay
$W$ bosons. The $W$ bosons exhibit softer transverse-momentum
spectra than the top quarks, while the two
$W$-boson categories show broadly similar
distributions, with modest differences
reflecting their production and decay origins. The invariant mass of the $t\bar{t}W^{+}W^{-}$
system, $m_{t\bar{t}WW}$, is calculated from
the combined four-momenta of the top quark,
antiquark, and two associated $W$ bosons.
As shown in
Fig.~\ref{fig:ttww_production_dynamics}(c),
the distribution begins near the kinematic
production threshold,
$2m_t+2m_W\simeq506~\mathrm{GeV}$,
and extends toward higher invariant masses,
illustrating the characteristic energy scale
of the production process and the broad range
of partonic center-of-mass energies accessible
at the LHC.
The transverse activity of the system is
characterized by $H_T^{t\bar{t}WW}$, defined
as the scalar sum of the transverse momenta
of the same four particles.
Its distribution, shown in
Fig.~\ref{fig:ttww_production_dynamics}(d),
complements the invariant-mass distribution
by characterizing the transverse momentum
scale of the production process. Figure~\ref{fig:ttww_production_dynamics}(e)
compares the invariant-mass distributions of
the associated and top-decay $W$-boson pairs.
The two distributions exhibit broadly similar
shapes, with a more pronounced peak for the
associated pair and modest differences in
the high-mass tails.
The longitudinal kinematics of the associated
$W^{+}W^{-}$ system are illustrated in
Fig.~\ref{fig:ttww_production_dynamics}(f)
through its absolute rapidity,
$|y_{WW}^{\mathrm{assoc}}|$.
The distribution peaks near zero and decreases
toward larger absolute rapidities, indicating
that the associated $W$-boson pair is
predominantly produced in the central
rapidity region.


\begin{figure*}[!t]
\centering

\includegraphics[width=\textwidth]
{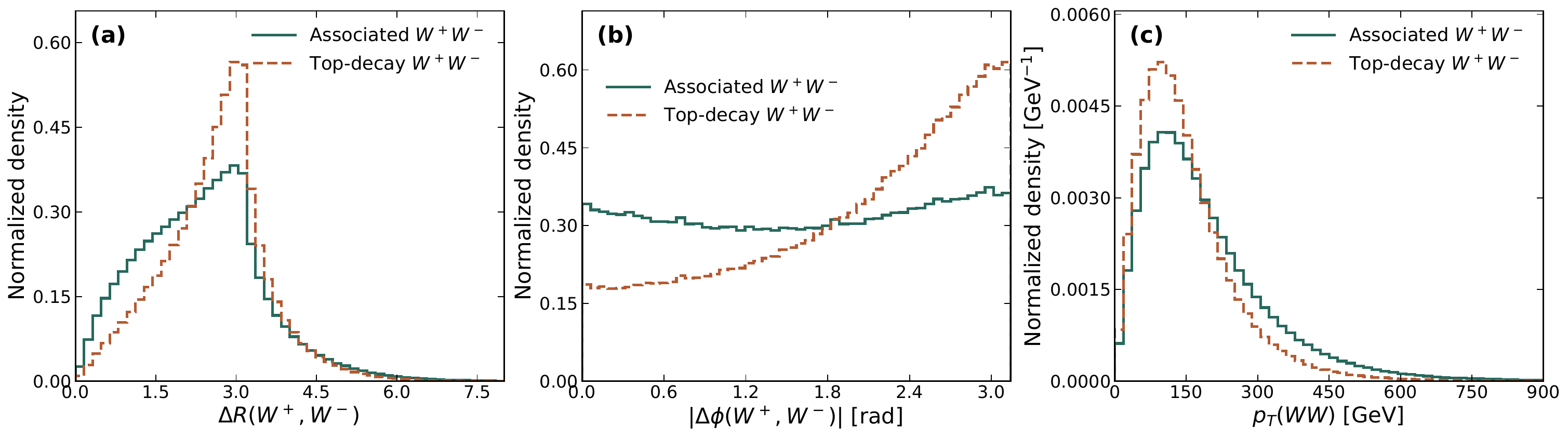}

\caption{
Normalized generator-level distributions of
(a) angular separation $\Delta R$,
(b) absolute azimuthal separation $|\Delta\phi|$,
and (c) transverse momentum $p_T(WW)$
of the $W$-boson pairs in
$t\bar{t}W^{+}W^{-}$ production at
$\sqrt{s}=13~\mathrm{TeV}$.
Solid green and dashed orange curves represent
associated and top-decay $W$-boson pairs,
respectively.
}
\label{fig:ttww_w_pair_comparison}

\end{figure*}

The angular correlations and transverse-momentum
properties of the $W$-boson pairs are further
examined in Fig.~\ref{fig:ttww_w_pair_comparison}.
As shown in Fig.~\ref{fig:ttww_w_pair_comparison}(a),
the associated $W$-boson pair exhibits a
broader $\Delta R$ distribution, with a larger
relative contribution at smaller angular
separations, whereas the top-decay pair
exhibits a more pronounced peak near
$\Delta R\simeq3$.
The absolute azimuthal separation, shown in
Fig.~\ref{fig:ttww_w_pair_comparison}(b),
reveals a stronger preference for nearly
opposite azimuthal directions among the
top-decay $W$ bosons, while the associated
pair exhibits a comparatively uniform
$|\Delta\phi|$ distribution.
The stronger back-to-back tendency of the
top-decay $W$ bosons is consistent with
the kinematic correlations of the parent
$t\bar{t}$ system. The transverse momentum of each $W$-boson
pair, $p_T(WW)$, is calculated from the
vector sum of the transverse momenta of
its constituent bosons.
As shown in
Fig.~\ref{fig:ttww_w_pair_comparison}(c),
the associated $W^{+}W^{-}$ system exhibits
a broader distribution with a more pronounced
high-$p_T$ tail than the top-decay pair.
This behavior is consistent with the different
kinematic origins of the two pairs:
the associated $W^{+}W^{-}$ system recoils
against the $t\bar{t}$ system and any
additional radiation, whereas the top-decay
$W$ bosons inherit their kinematics from
their parent top quarks.


These generator-level observations provide
insight into the underlying signal topology
and motivate the exploration of related
kinematic observables and intermediate
particle representations in the subsequent
detector-level analysis.

\section{Monte Carlo Simulation}
\label{sec:simulation}

Signal and background event samples are generated for proton--proton
collisions at center-of-mass energies of $\sqrt{s}=13$ and $13.6$~TeV,
corresponding to the Run~2 and Run~3 collision energies considered
in this study.
The Standard Model $t\bar{t}W^{+}W^{-}$ signal process is calculated
at next-to-leading-order (NLO) accuracy in QCD using
\textsc{MadGraph5\_aMC@NLO} v3.5.16~\cite{MG5}.
The calculation is performed in the four-flavor scheme (4FS),
following Ref.~\cite{Maltoni:2015ena}, to avoid contributions
involving additional intermediate top-quark resonances that
would require a dedicated subtraction procedure in the
five-flavor scheme (5FS).
The MSTW2008 NLO parton distribution functions
(PDFs)~\cite{MSTW2008} are employed, specifically the
\texttt{MSTW2008nlo68cl\_nf4} PDF set, together with the
corresponding value and evolution of the strong coupling
constant $\alpha_s$.
The top-quark and $W$-boson masses are set to
$m_t=173.0~\mathrm{GeV}$ and $m_W=80.4~\mathrm{GeV}$,
respectively.
All remaining Standard Model input parameters are taken
from the default implementation of
\textsc{MadGraph5\_aMC@NLO}, unless otherwise specified.

Following the scale prescription of Ref.~\cite{Maltoni:2015ena},
the central renormalization and factorization scales are set
equal to the geometric mean of the transverse masses of the
top quark, antiquark, and two associated $W$ bosons,
\begin{equation}
\mu_R=\mu_F=\mu_g=
\left(
m_{T,t}\,
m_{T,\bar t}\,
m_{T,W^+}\,
m_{T,W^-}
\right)^{1/4},
\label{eq:ttww_dynamic_scale}
\end{equation}
where $m_{T,i}=\sqrt{m_i^2+p_{T,i}^2}$ denotes the transverse
mass of particle $i$.
Additional partons arising from real-emission contributions
at NLO are not included in the scale definition.
The theoretical uncertainties associated with missing
higher-order QCD corrections are estimated by independently
varying the renormalization and factorization scales by
factors of $0.5$, $1$, and $2$ around their central values.

The inclusive signal production cross sections presented
in Section~\ref{sec:ttww} are calculated at fixed-order
NLO accuracy with stable top quarks and associated
$W$ bosons, without parton showering.
For the detector-level analysis, dedicated signal samples
are generated at NLO accuracy and matched to the
\textsc{Pythia}~8 parton shower~\cite{PYTHIA}
using the MC@NLO formalism.
The same PDF set, dynamical scale prescription, and
Standard Model input parameters are employed in both
the fixed-order calculations and the NLO signal event
generation.
The decays of the unstable heavy particles are simulated
using \textsc{MadSpin}~\cite{MadSpin}, which preserves
spin correlations in the decay chains within the
narrow-width approximation.
Electrons and muons originating from leptonic $\tau$-lepton
decays are retained in the simulated samples and are subject
to the same reconstruction and event-selection requirements
as those produced directly in $W$-boson decays.

The Standard Model background samples are generated using
\textsc{MadGraph5\_aMC@NLO}.
Processes generated at NLO accuracy in QCD include
inclusive $t\bar{t}$ production, $W+$jets and
Drell--Yan ($Z/\gamma^{*}+$jets) production,
top-quark pair production in association with additional
bosons ($t\bar{t}W$, $t\bar{t}Z$, $t\bar{t}H$, and
$t\bar{t}\gamma$), four-top-quark production
($t\bar{t}t\bar{t}$), single-top-associated production
($tZq$), diboson production
($W^{+}W^{-}$, $WZ$, $ZZ$, and $Z\gamma$),
and triboson production.
Additional background processes, including
$t\bar{t}ZZ$, $t\bar{t}WZ$, $t\bar{t}HH$,
$tWZ$, and same-sign $WW$ production, are generated
at leading-order (LO) accuracy.
The MSTW2008 NLO PDF set~\cite{MSTW2008} is employed
in the five-flavor scheme for the background samples.
The simulated background contributions are normalized
to their corresponding theoretical production cross
sections, including higher-order QCD corrections
where available.
The estimation and treatment of the different background
contributions are described in Section~\ref{sec:backgrounds}.

Parton showering, hadronization, and underlying-event
simulation are performed using \textsc{Pythia}~8 for
both signal and background samples.
Detector effects are modeled using the
\textsc{Delphes}~3 fast-simulation framework~\cite{DELPHES},
with CMS detector configurations corresponding to the
Run~2 and Run~3 data-taking periods.
The detector response and pileup conditions are modeled
separately for each running period, accounting for
differences in the experimental conditions between
the two runs.
Within each running period, the same detector simulation,
jet reconstruction, and physics-object reconstruction
procedures are applied consistently to the signal
and background samples.

\section{Event Selection and Signal Region Definition}
\label{sec:selection}

\subsection{Physics Object Definition and Selection}
\label{subsec:object_reconstruction}

Reconstructed physics objects obtained from the
\textsc{Delphes} detector simulation are selected
according to the following requirements.
Electrons are required to satisfy $p_T>10~\mathrm{GeV}$
and $|\eta|<2.5$, excluding the transition region between
the barrel and endcap electromagnetic calorimeters,
$1.4442<|\eta|<1.566$.
Muons are required to satisfy $p_T>10~\mathrm{GeV}$
and $|\eta|<2.4$.
A relative isolation requirement of $I_{\rm rel}<0.15$
is imposed on both electron and muon candidates,
with a pileup correction applied to the electron isolation.
Both lepton types are required to be consistent with
originating from the primary interaction vertex by
satisfying the transverse and longitudinal impact-parameter
requirements $|d_0|<0.05~\mathrm{cm}$ and
$|d_z|<0.10~\mathrm{cm}$, respectively.

Jets are reconstructed using the anti-$k_T$ clustering
algorithm with a distance parameter of $R=0.4$
\cite{Cacciari:2008gp}, as implemented in
\textsc{FastJet}~\cite{FastJet}.
Selected jets are required to satisfy
$p_T>25~\mathrm{GeV}$ and $|\eta|<2.4$.
Jets originating from bottom quarks are identified using
the parametrized CMS $b$-tagging performance corresponding
to the loose working point implemented in the
\textsc{Delphes} detector configuration.
The missing transverse momentum, $\vec{p}_T^{\,\mathrm{miss}}$,
is obtained from the reconstructed event, and its magnitude
is denoted by $p_T^{\mathrm{miss}}$.

To avoid double counting of reconstructed objects,
an overlap-removal procedure is applied.
Electron candidates separated from a selected muon by
$\Delta R<0.05$ are discarded, while jets lying within
$\Delta R<0.4$ of a selected lepton are removed from
the jet collection.


\subsection{Baseline Event Selection}
\label{subsec:baseline_selection}

A common baseline event selection is applied before defining
the individual analysis channels.
The selection is designed to retain high signal acceptance
across the multilepton final states while suppressing
background contributions.
Candidate events are required to contain at least two
selected electrons or muons.
The leading and subleading leptons must satisfy
$p_T^{\ell_1}>25~\mathrm{GeV}$ and
$p_T^{\ell_2}>20~\mathrm{GeV}$, respectively.
The lepton transverse-momentum thresholds are chosen to be
broadly consistent with the trigger requirements employed
in experimental multilepton analyses by the ATLAS and CMS
collaborations~\cite{CMS:2017roi,ATLAS:2016tqf}.
For events containing exactly two selected leptons,
a same-sign charge requirement is imposed, while no charge
requirement is applied to events with three or more leptons
at this stage.
To exploit the presence of bottom quarks originating from
the top-quark decays, candidate events are additionally
required to contain at least two reconstructed jets,
of which at least one must be $b$-tagged.
More restrictive requirements on the jet and $b$-jet
multiplicities are introduced in the channel-specific
signal-region definitions.

\begin{figure*}[!t]
    \centering
    \includegraphics[width=0.95\textwidth]
    {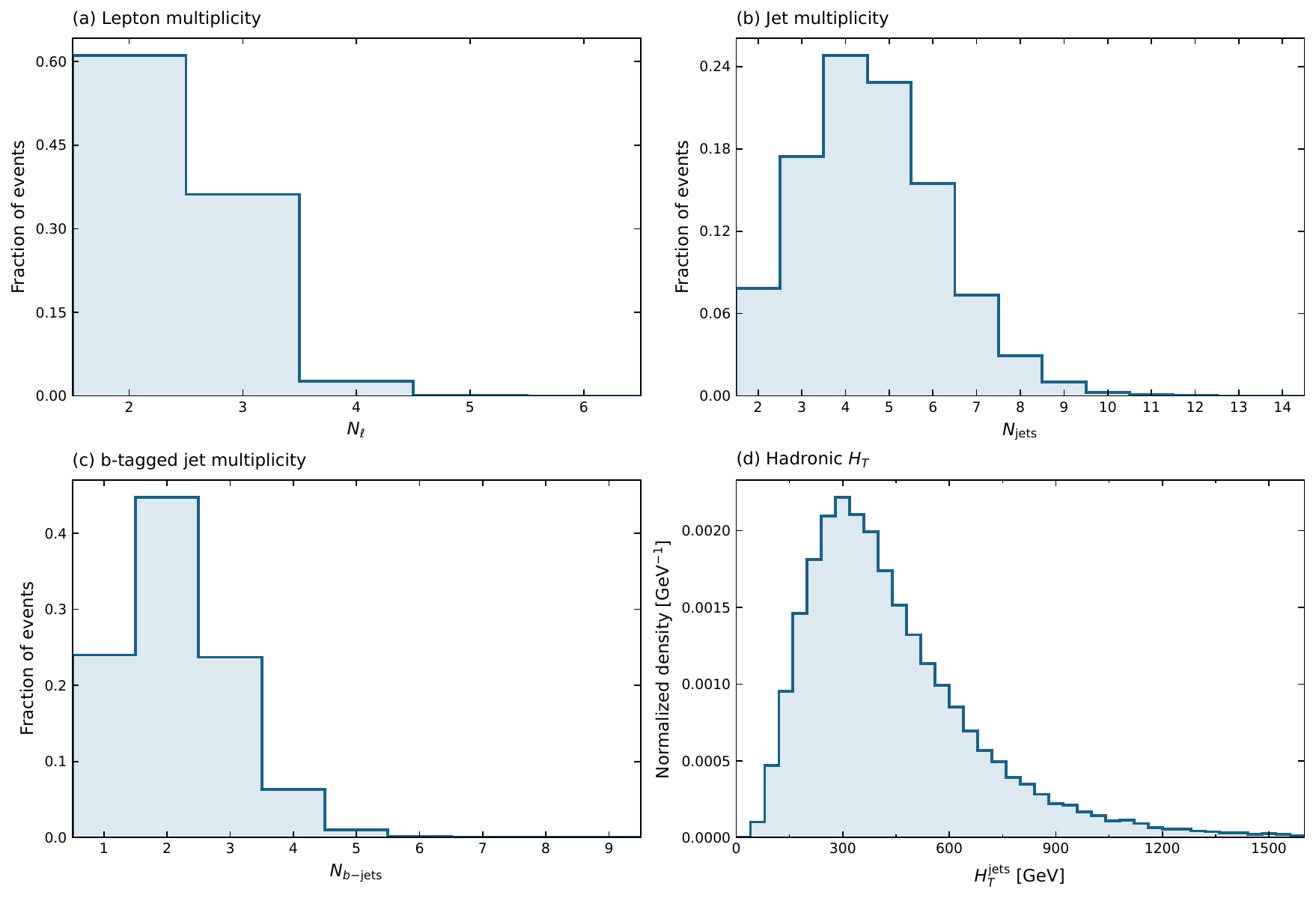}
    \caption{
    Normalized detector-level distributions for
    Standard Model $t\bar{t}W^{+}W^{-}$ signal events
    after the common baseline selection:
    (a) reconstructed lepton multiplicity,
    (b) reconstructed jet multiplicity,
    (c) $b$-tagged jet multiplicity, and
    (d) scalar sum of the transverse momenta of
    selected jets, $H_T$.
    }
    \label{fig:baseline_distributions}
\end{figure*}

The hadronic activity of the event is characterized by
$H_T$, defined as the scalar sum of the transverse
momenta of the selected jets,
\begin{equation}
H_T = \sum_{\text{selected jets}} p_T^j,
\label{eq:ht_definition}
\end{equation}
where the sum runs over all jets satisfying the
reconstruction and selection requirements described
in Section~\ref{subsec:object_reconstruction}.
Figure~\ref{fig:baseline_distributions} shows the
reconstructed lepton, jet, and $b$-tagged jet
multiplicities, together with the $H_T$ distribution,
for signal events passing the common baseline selection.

Following the same-sign requirement in dilepton events,
the lepton multiplicity distribution remains dominated
by two-lepton events, with progressively smaller
contributions from trilepton and four-lepton final states.
The reconstructed jet multiplicity peaks at approximately
four jets, with a substantial fraction of events containing
five or more jets.
The $b$-tagged jet multiplicity peaks at two identified
$b$ jets, consistent with the two bottom quarks produced
in the top-quark decays.
The $H_T$ distribution peaks around
$300$--$350~\mathrm{GeV}$ and exhibits a gradually
decreasing tail extending toward higher values.
These distributions characterize the reconstructed
signal topology and motivate the separation into
multilepton channels and signal regions with different
jet, $b$-jet, and hadronic activity requirements.


\subsection{Channel Selection and Signal Regions}
\label{subsec:signal_regions}

Following the common baseline selection, events are
classified into three mutually exclusive analysis channels
according to the reconstructed lepton multiplicity and
charge requirements: same-sign dilepton (SS2L),
trilepton (3L), and four-lepton (4L).
Channel-specific selection requirements and signal-region
definitions are introduced to exploit differences in
the reconstructed signal topology, the background
composition, and the extent to which the underlying
hadronic resonances can be reconstructed.
The corresponding selections and signal-region definitions
are summarized in Table~\ref{tab:signal_regions}.
\begin{table}[htbp]
\centering
\caption{
Summary of the channel-specific selection requirements
and exclusive signal-region definitions.
All requirements are applied in addition to the
common baseline selection.
In the 3L channel, the $Z$-boson veto is applied
to all opposite-sign same-flavor (OSSF) lepton pairs.
}
\label{tab:signal_regions}

\renewcommand{\arraystretch}{1.35}
\setlength{\tabcolsep}{9pt}

\begin{tabular}{llccl}
\toprule
Channel & Region & $N_{\mathrm{jets}}$ & $N_b$
& Channel-specific selection \\
\midrule

\multirow{3}{*}{SS2L}
& SR0 & $\geq 6$ & $\geq 2$
& \multirow{3}{*}{\makecell[l]{
$m_{\ell\ell}>20~\mathrm{GeV}$\\
$H_T>300~\mathrm{GeV}$}} \\
& SR1 & $4$--$5$ & $\geq 2$ & \\
& SR2 & $\geq 4$ & $=1$ & \\

\midrule

\multirow{2}{*}{3L}
& SR0 & $\geq 4$ & $\geq 2$
& \multirow{2}{*}{
$|m_{\ell\ell}^{\mathrm{OSSF}}-m_Z|
\geq15~\mathrm{GeV}$} \\
& SR1 & $\geq 3$ & $=1$ & \\

\midrule

4L & SR0 & $\geq 2$ & $\geq 1$ & --- \\

\bottomrule
\end{tabular}
\end{table}

\paragraph{Same-sign dilepton (SS2L) channel}

The SS2L channel is defined by events containing exactly
two isolated leptons with the same electric charge.
All possible flavor combinations,
$e^\pm e^\pm$, $e^\pm\mu^\pm$, and
$\mu^\pm\mu^\pm$, are considered.
To suppress background contributions involving
low-mass lepton pairs, including those associated
with photon conversions and low-mass resonances,
the dilepton invariant mass is required to satisfy
$m_{\ell\ell}>20~\mathrm{GeV}$.
The large hadronic activity characteristic of the
signal is further exploited by requiring
$H_T>300~\mathrm{GeV}$.
This threshold is chosen by maximizing the expected
signal significance and provides effective suppression
of backgrounds with comparatively low hadronic activity,
particularly inclusive $t\bar{t}$ production, while
maintaining a high signal acceptance.
Events are further categorized into three exclusive
signal regions according to the reconstructed jet and
$b$-jet multiplicities.
In SR0, the presence of at least six reconstructed jets,
including at least two $b$-tagged jets, provides sufficient
objects to construct two hadronic $W$-boson candidates
and a hadronic top-quark candidate.
This offers greater opportunities for reconstructing
the underlying signal topology and exploiting the
kinematic correlations among its decay products.
In contrast, events in SR1 and SR2 contain fewer
reconstructed jets or $b$-tagged jets, limiting the
extent to which the hadronic resonances can be reconstructed.
Treating these event categories separately allows the
analysis to exploit the kinematic information available
within each region.

\paragraph{Trilepton (3L) channel}

The 3L channel is defined by events containing exactly
three isolated leptons.
All flavor combinations, $eee$, $ee\mu$,
$e\mu\mu$, and $\mu\mu\mu$, are considered.
Events containing an opposite-sign same-flavor (OSSF)
lepton pair satisfying $|m_{\ell\ell}-m_Z|<15~\mathrm{GeV}$
are rejected to suppress backgrounds involving
on-shell $Z$-boson production.
In the signal topology with three leptonically
decaying $W$ bosons, the remaining hadronically
decaying $W$ boson provides two light quarks
alongside the two bottom quarks from the top-quark
decays.
Depending on its origin, the hadronically decaying
$W$ boson may also allow the reconstruction of
a hadronic top-quark candidate.
SR0 requires at least four reconstructed jets and
at least two $b$-tagged jets, providing greater
opportunities for forming hadronic resonance
candidates.
SR1 retains events with at least three reconstructed
jets and exactly one $b$-tagged jet, allowing partially
reconstructed signal topologies to contribute to
the analysis.

\paragraph{Four-lepton (4L) channel}

The 4L channel is defined by events containing exactly
four isolated leptons, including all flavor combinations
$eeee$, $eee\mu$, $ee\mu\mu$, $e\mu\mu\mu$,
and $\mu\mu\mu\mu$.
In the signal topology with four leptonically decaying
$W$ bosons, the hadronic final state is primarily
characterized by the two $b$ quarks originating from
the top-quark decays, together with possible additional
QCD radiation.
Given the distinctive multilepton signature and the
limited expected signal yield, a single signal region
is defined using the jet and $b$-jet requirements
of the common baseline selection.
No additional invariant-mass veto or hadronic activity
requirement is imposed.

\section{Background Estimation}
\label{sec:backgrounds}

The backgrounds to Standard Model $t\bar{t}W^{+}W^{-}$
production arise from processes producing multiple
reconstructed leptons in association with jets and
$b$-tagged jets.
Based on the origin and reconstruction properties
of the selected leptons, the background contributions
are classified into three categories: prompt multilepton
backgrounds, backgrounds containing nonprompt or
misidentified leptons, and backgrounds arising from
lepton charge misidentification.

\subsection{Background Composition and Modeling}
\label{subsec:background_processes}

Prompt multilepton backgrounds originate from processes
containing genuine prompt leptons, primarily from
electroweak boson decays, including those produced
in top-quark decay chains.
The main sources include top-quark pair production
in association with electroweak or Higgs bosons,
four-top-quark production, and electroweak multiboson
production.
These processes can produce final states with lepton,
jet, and $b$-tagged jet multiplicities similar to
those of the signal and cannot be effectively
suppressed by lepton identification and isolation
requirements alone.
Among these backgrounds, $t\bar{t}W$ production
is particularly relevant to the SS2L and 3L channels.
Its theoretical description has been extensively
investigated, including higher-order QCD and
electroweak corrections
~\cite{Frederix_ttW_2018,Buonocore_ttW_2023},
as well as off-shell effects and spin correlations
in multilepton final states~\cite{Denner_ttW_2021}.
The complete set of simulated background processes
and their theoretical generation settings are described
in Section~\ref{sec:simulation}.

Nonprompt or misidentified lepton backgrounds arise
when leptons from heavy-flavor hadron decays or hadrons
misidentified as leptons satisfy the selection requirements.
The principal source of these backgrounds is expected
to be inclusive $t\bar{t}$ production, owing to its
large production cross section and the presence of
heavy-flavor jets.
Semileptonic $t\bar{t}$ events can contribute to the
SS2L channel through an additional nonprompt or
misidentified lepton, while dileptonic $t\bar{t}$
events can populate the 3L channel through the
same mechanism.
Contributions from $W+$jets and Drell--Yan production
are suppressed by the jet and $b$-tagged jet
multiplicity requirements, particularly in regions
requiring at least two $b$-tagged jets.
Background contributions requiring multiple nonprompt
or misidentified leptons are expected to be strongly
suppressed, owing to the much lower probability of
reconstructing two or more such leptons in the same event.

A separate reducible background arises from lepton
charge misidentification in the SS2L channel, where
processes producing opposite-sign lepton pairs can
enter the same-sign signal regions through an
incorrectly reconstructed lepton charge.
An important source is dileptonic $t\bar{t}$ production,
owing to its large production cross section and
similar hadronic event topology.
Charge misidentification predominantly affects
electrons, for which bremsstrahlung in the detector
material, sometimes followed by photon conversion,
can complicate track reconstruction.
The corresponding probability is generally much
smaller for muons.

The prompt background contributions are estimated
directly from Monte Carlo simulation, with the
simulated events subjected to the same reconstruction
and event-selection requirements as the signal.
In experimental multilepton analyses, backgrounds
arising from nonprompt or misidentified leptons are
typically estimated using data-driven methods based
on dedicated control samples.
In the absence of collision data, these contributions
are estimated in the present phenomenological study
using simulated events, supplemented by an efficiency-based
parametrization of the performance of multivariate
lepton-identification techniques, as described in
Section~\ref{subsec:lepton_identification}.
The electron charge-misidentification contribution
is estimated separately using a probability-based
reweighting procedure, described in
Section~\ref{subsec:charge_misidentification}.
The simulated background yields are normalized to
the corresponding production cross sections and
integrated luminosities.

\subsection{Nonprompt Background Estimation}
\label{subsec:lepton_identification}

Given the small production cross section of
$t\bar{t}W^{+}W^{-}$, effective suppression of
nonprompt and misidentified leptons is essential
for achieving sufficient signal sensitivity.
Conventional cut-based lepton identification and
isolation requirements alone may not provide
adequate background rejection while maintaining
high prompt-lepton efficiency.
Multivariate lepton-identification techniques have
therefore been employed in experimental multilepton
analyses~\cite{CMS_ttH_2018,CMS_4top_2023,
ATLAS_4top_2023}.
These discriminants exploit correlations among
observables related to lepton isolation, track
impact parameters, and the properties of nearby
jets to distinguish prompt leptons from nonprompt
or misidentified leptons.

Rather than developing and implementing a dedicated
multivariate lepton-identification discriminant,
its performance is parametrized in the present
study using selection efficiencies extracted
from published receiver operating characteristic
(ROC) curves~\cite{CMS_4top_2023}.
The prompt-lepton selection efficiencies are taken
to be $\varepsilon_{\mathrm{p}}^{e}\approx0.93$
and $\varepsilon_{\mathrm{p}}^{\mu}\approx0.965$,
while the corresponding nonprompt-lepton selection
efficiencies are
$\varepsilon_{\mathrm{np}}^{e}\approx0.007$
and $\varepsilon_{\mathrm{np}}^{\mu}\approx0.011$,
respectively.
The adopted working point provides high
prompt-lepton efficiency while strongly suppressing
nonprompt and misidentified leptons.

The origin of each reconstructed lepton is determined
using generator-level matching, and the corresponding
selection efficiency is assigned according to its
flavor and origin.
Assuming independent identification efficiencies
for the selected leptons, an event-level identification
weight is defined as
\begin{equation}
w_{\mathrm{MVA}}
=
\prod_{i\in\mathrm{prompt}}
\varepsilon_{\mathrm{p}}^{(i)}
\prod_{j\in\mathrm{nonprompt}}
\varepsilon_{\mathrm{np}}^{(j)},
\label{eq:mva_weight}
\end{equation}
where $\varepsilon_{\mathrm{p}}^{(i)}$ and
$\varepsilon_{\mathrm{np}}^{(j)}$ denote the
flavor-dependent selection efficiencies for prompt
and nonprompt or misidentified leptons, respectively.
The resulting factor is applied to the original
Monte Carlo event weight, thereby incorporating
the experimentally reported multivariate
lepton-identification performance into the predicted
event yields and kinematic distributions.
This procedure is applied consistently to both
signal and background samples.

\subsection{Electron Charge Misidentification}
\label{subsec:charge_misidentification}

\begin{figure}[htbp]
\centering
\includegraphics[width=0.85\linewidth]
{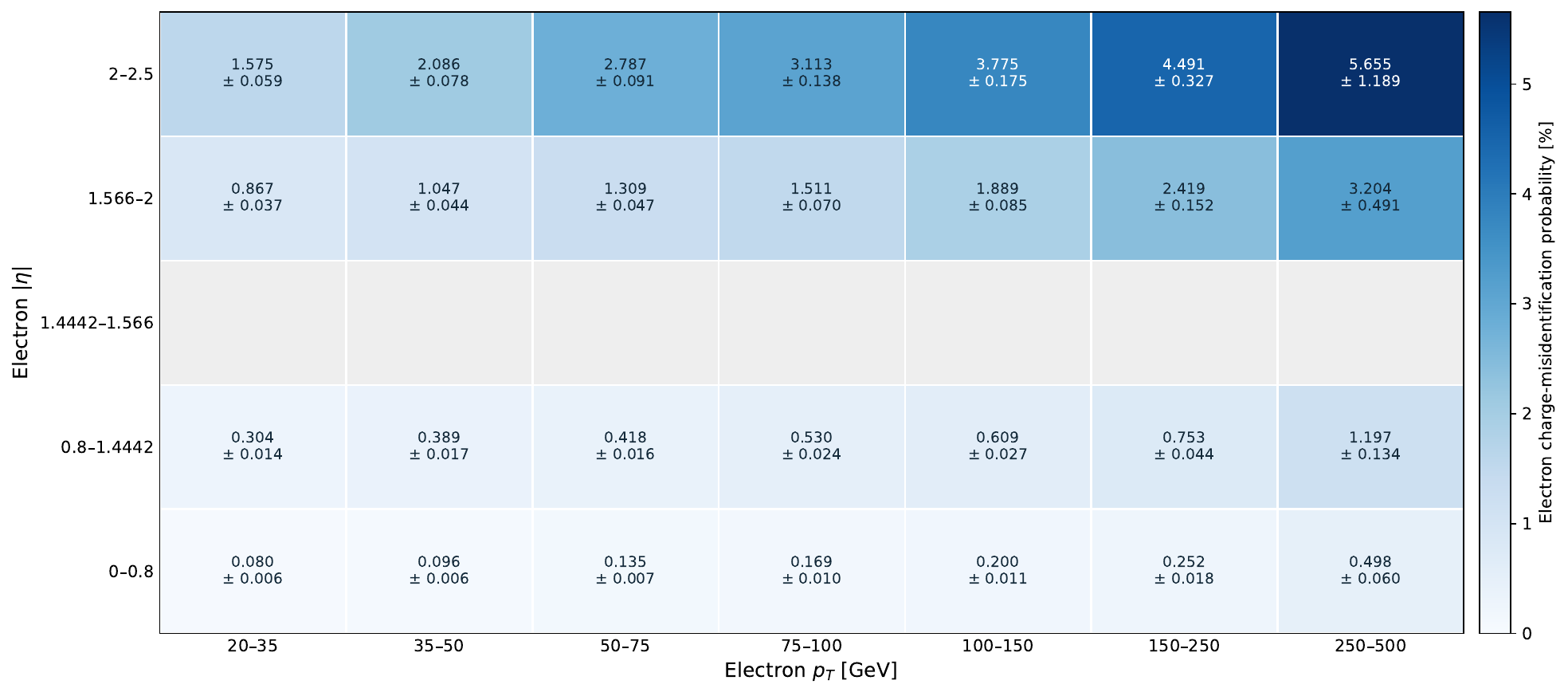}
\caption{
Electron charge-misidentification probability
as a function of the reconstructed electron
transverse momentum $p_T$ and absolute
pseudorapidity $|\eta|$, obtained for the
combined SS2L signal regions.
The probabilities and their statistical
uncertainties are expressed as percentages.
}
\label{fig:electron_chargeflip}
\end{figure}

The electron charge-misidentification probability
is estimated using simulated Drell--Yan events
as a function of the reconstructed electron
transverse momentum $p_T$ and absolute
pseudorapidity $|\eta|$.
The probability is determined from the fraction
of reconstructed electrons whose charge differs
from that of the corresponding generator-level
electron,
\begin{equation}
P_{\mathrm{mis}}(p_T,|\eta|)
=
\frac{N_{\mathrm{mis}}(p_T,|\eta|)}
     {N_{\mathrm{tot}}(p_T,|\eta|)},
\label{eq:charge_misidentification_probability}
\end{equation}
where $N_{\mathrm{mis}}$ and $N_{\mathrm{tot}}$
denote the number of electrons with incorrectly
reconstructed charge and the total number of
selected electrons, respectively, in each
kinematic bin.
To improve the statistical precision of the
estimated probabilities, a common probability
map is derived for the combined SS2L signal
regions, as shown in
Fig.~\ref{fig:electron_chargeflip}.
The resulting probability map is used to estimate
the charge-misidentification background contribution
in each SS2L signal region separately.
For this purpose, simulated events containing
opposite-sign lepton pairs are selected using
the same event-selection requirements as those
of the corresponding SS2L signal region,
except for the lepton charge requirement.
Neglecting the charge-misidentification probability
for muons, the contribution from the $e\mu$
final state is estimated by assigning each event
a weight given by
\begin{equation}
w_{e\mu}
=
\frac{P_e}{1-P_e},
\label{eq:chargeflip_emu}
\end{equation}
where $P_e$ is the charge-misidentification
probability of the electron, obtained from the
probability map according to its reconstructed
$p_T$ and $|\eta|$.
For the $ee$ final state, assuming independent
charge-misidentification probabilities for the
two electrons, the corresponding event weight is
\begin{equation}
w_{ee}
=
\frac{
P_1(1-P_2)+P_2(1-P_1)
}{
(1-P_1)(1-P_2)+P_1P_2
},
\label{eq:chargeflip_ee}
\end{equation}
where $P_1$ and $P_2$ are the charge-misidentification
probabilities of the two electrons.
The numerator represents the probability that
exactly one electron has an incorrectly reconstructed
charge, while the denominator accounts for the
probability that the reconstructed lepton pair
retains its opposite-sign configuration.
These weights are applied to the original
Monte Carlo event weights to obtain the expected
charge-misidentification background yields and
kinematic distributions in each signal region.

The charge-misidentification probability map obtained
in this study relies on the detector response
parametrized in Delphes.
A more accurate determination of these probabilities
would require a full detector simulation accounting
for the detailed material budget, electromagnetic
interactions of electrons with the detector material,
and track reconstruction, supplemented by validation
and corrections using collision data.
Furthermore, the charge-misidentification probabilities
depend on the electron-identification criteria, which
in the present study differ from those employed in
experimental analyses.
Nevertheless, the probability map obtained in this
study exhibits the expected physical behavior,
with higher charge-misidentification probabilities
at larger electron transverse momenta and absolute
pseudorapidities.
It therefore provides a realistic approximation of
these kinematic dependencies within the scope of
the present phenomenological study.

\subsection{Kinematic Characteristics of Multilepton Final States}
\label{subsec:multilepton_kinematics}

The multilepton final states arising from
$t\bar{t}W^{+}W^{-}$ production exhibit different
background compositions and kinematic characteristics,
reflecting the possible leptonic and hadronic decay
configurations of the top quarks and $W$ bosons.
Although the event-selection requirements suppress
a substantial fraction of the Standard Model
backgrounds, several processes remain kinematically
similar to the signal.
The following discussion examines the background
composition and representative kinematic distributions
in the SS2L, 3L, and 4L channels, emphasizing the
physical properties of the reconstructed final states
and their relevance to signal--background discrimination.

\subsubsection{Same-sign dilepton channel}
\label{subsubsec:ss2l_kinematics}

\begin{figure*}[!t]
    \centering
    \includegraphics[width=0.98\textwidth]
    {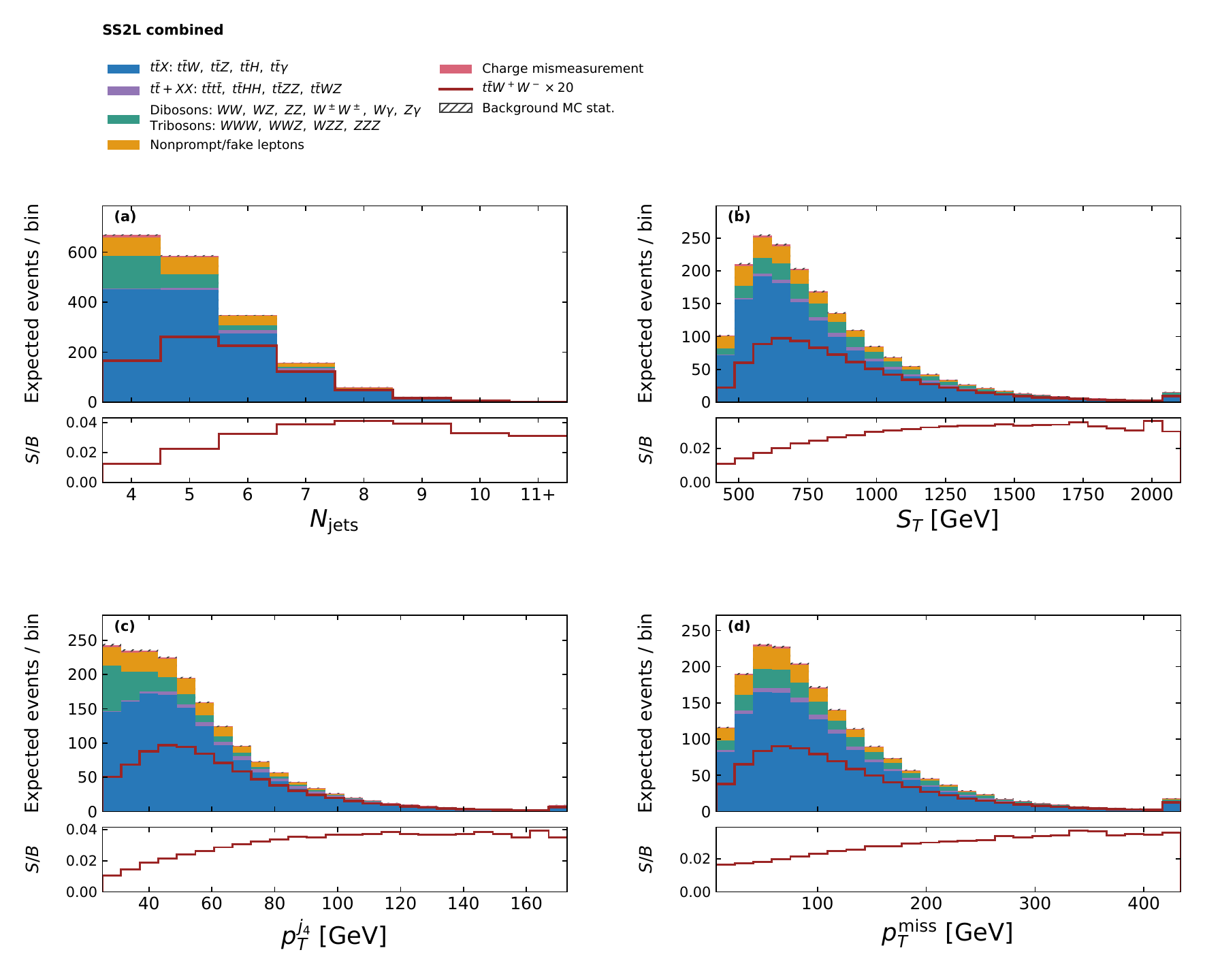}
    \caption{
    Expected signal and background distributions
    in the combined SS2L signal regions at
    $\sqrt{s}=13~\mathrm{TeV}$ and an integrated
    luminosity of $138~\mathrm{fb}^{-1}$:
    (a) $N_{\mathrm{jets}}$,
    (b) $S_T$,
    (c) $p_T^{j_4}$, and
    (d) $p_T^{\mathrm{miss}}$.
    The signal is scaled by a factor of 20
    for visibility, and the hatched bands
    indicate the background MC statistical
    uncertainties. The lower panels show
    the signal-to-background ratio ($S/B$)
    using the unscaled signal.
    }
    \label{fig:ss2l_combined_kinematics}
\end{figure*}

Figure~\ref{fig:ss2l_combined_kinematics}
presents the expected signal and background
distributions for four representative kinematic
observables in the combined SS2L signal regions.
The background composition is dominated by
$t\bar{t}X$ production, with sizable contributions
from diboson and triboson production and processes
involving nonprompt or misidentified leptons.
Smaller contributions arise from higher-multiplicity
top-quark processes and electron charge
misidentification.

The reconstructed jet multiplicity, $N_{\mathrm{jets}}$,
shown in Fig.~\ref{fig:ss2l_combined_kinematics}(a),
is sensitive to the hadronic activity associated with
$t\bar{t}W^{+}W^{-}$ production.
The signal exhibits a relatively enhanced contribution
at larger jet multiplicities, consistent with the
presence of two hadronically decaying $W$ bosons
in the SS2L signal topology.
The relative contributions from diboson and triboson
production and processes involving nonprompt leptons
generally decrease with increasing jet multiplicity,
while $t\bar{t}X$ production remains the dominant
background.
The signal-to-background ratio increases from
approximately $1.2\%$ for events with four jets
to about $4\%$ for events with seven or eight jets.
Complementary information is provided by the scalar
transverse-momentum sum, $S_T$, defined as the scalar
sum of the transverse momenta of all selected jets
and leptons and the missing transverse momentum.
As shown in Fig.~\ref{fig:ss2l_combined_kinematics}(b),
the signal exhibits a harder $S_T$ distribution,
reflecting the characteristic energy scale of the
production and decay of multiple heavy particles.
A similar behavior is observed in the transverse
momentum of the fourth-leading jet, $p_T^{j_4}$,
shown in Fig.~\ref{fig:ss2l_combined_kinematics}(c).
This observable complements the jet multiplicity
by probing the momentum scale of the additional
hadronic activity.
For both $S_T$ and $p_T^{j_4}$, the
signal-to-background ratio reaches approximately
$3$--$4\%$ at higher values.

The missing transverse momentum, $p_T^{\mathrm{miss}}$,
shown in Fig.~\ref{fig:ss2l_combined_kinematics}(d),
probes the invisible component of the final state,
arising primarily from neutrinos produced in
leptonic $W$-boson decays.
Although several background processes also contain
genuine missing transverse momentum, differences
in the production and decay kinematics lead to
different $p_T^{\mathrm{miss}}$ distributions.
The relative signal contribution generally increases
toward larger missing transverse momenta, with the
signal-to-background ratio reaching approximately
$3.5\%$.

\subsubsection{Trilepton channel}
\label{subsubsec:3l_kinematics}

\begin{figure*}[!t]
    \centering
    \includegraphics[width=0.98\textwidth]
    {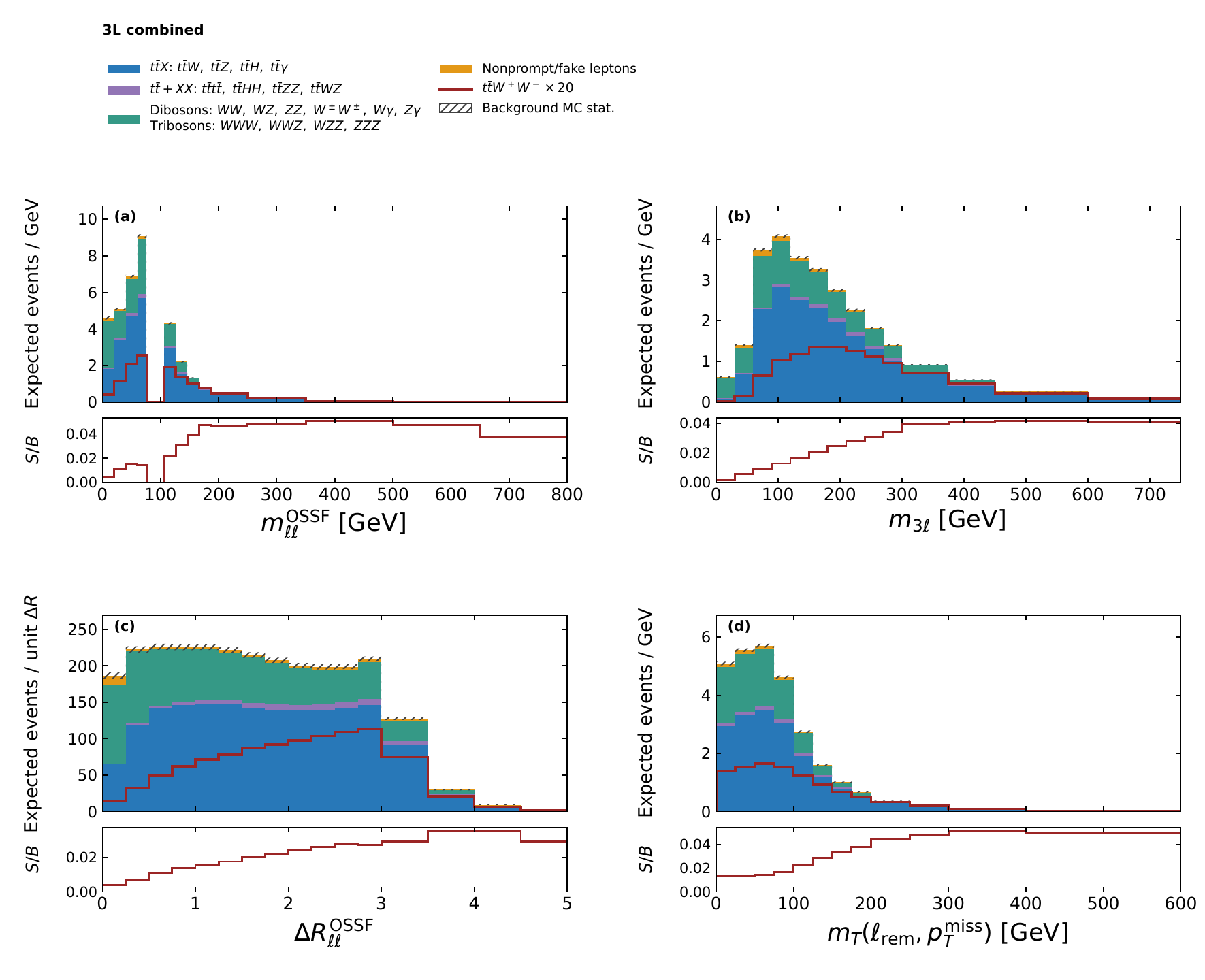}
    \caption{
    Expected signal and background distributions
    in the combined 3L signal regions at
    $\sqrt{s}=13~\mathrm{TeV}$ and an integrated
    luminosity of $138~\mathrm{fb}^{-1}$:
    (a) $m_{\ell\ell}^{\mathrm{OSSF}}$,
    (b) $m_{3\ell}$,
    (c) $\Delta R_{\ell\ell}^{\mathrm{OSSF}}$,
    and (d) $m_T(\ell_{\mathrm{rem}},
    p_T^{\mathrm{miss}})$.
    The signal is scaled by a factor of 20
    for visibility, and the hatched bands
    indicate the background MC statistical
    uncertainties. The lower panels show
    the signal-to-background ratio ($S/B$)
    using the unscaled signal.
    }
    \label{fig:3l_combined_kinematics}
\end{figure*}

Figure~\ref{fig:3l_combined_kinematics}
presents the expected signal and background
distributions for four representative observables
characterizing the leptonic topology of the combined
3L signal regions.
The requirement of an additional charged lepton
with respect to the SS2L channel changes the relative
importance of the background processes.
The background composition is dominated by
$t\bar{t}X$ production, with substantial contributions
from diboson and triboson production, particularly
in the lower invariant-mass and transverse-mass
regions.
The contribution from nonprompt or misidentified
leptons is considerably smaller than in the SS2L
channel.

The invariant mass of the selected opposite-sign
same-flavor (OSSF) lepton pair,
$m_{\ell\ell}^{\mathrm{OSSF}}$, shown in
Fig.~\ref{fig:3l_combined_kinematics}(a),
is sensitive to the resonance structure of
backgrounds containing a $Z$ boson.
The depletion of events around the nominal
$Z$-boson mass reflects the invariant-mass veto
applied during event selection.
In contrast, the signal leptons originate
predominantly from different $W$-boson decays,
resulting in a broader, nonresonant invariant-mass
distribution.
The signal-to-background ratio increases above
the veto region, reaching approximately $5\%$
at larger dilepton invariant masses.
The angular separation of the selected OSSF
lepton pair, $\Delta R_{\ell\ell}^{\mathrm{OSSF}}$,
shown in Fig.~\ref{fig:3l_combined_kinematics}(c),
provides complementary information on the
kinematic correlations between these leptons,
which may originate from a common parent particle
in background processes but predominantly from
different parent particles in the signal.
The relative signal contribution increases toward
larger angular separations.
The three-lepton invariant mass, $m_{3\ell}$,
shown in Fig.~\ref{fig:3l_combined_kinematics}(b),
extends the characterization of the leptonic
system to all three selected leptons.
The signal exhibits a harder distribution
relative to the total background, with the
signal-to-background ratio reaching approximately
$4\%$ above $300~\mathrm{GeV}$.

The transverse mass constructed from the remaining
lepton, $\ell_{\mathrm{rem}}$, after selection of
the OSSF pair and the missing transverse momentum,
$m_T(\ell_{\mathrm{rem}},p_T^{\mathrm{miss}})$,
is shown in Fig.~\ref{fig:3l_combined_kinematics}(d).
It is defined as
\begin{equation}
m_T =
\sqrt{
2p_T^{\ell_{\mathrm{rem}}}
p_T^{\mathrm{miss}}
(1-\cos\Delta\phi)
},
\label{eq:trilepton_transverse_mass}
\end{equation}
where $\Delta\phi$ is the azimuthal separation
between the remaining lepton and the missing
transverse momentum vector.
For background processes in which the remaining
lepton and the missing transverse momentum
originate from a single leptonic $W$-boson decay,
the transverse mass is bounded by the $W$-boson
mass in the ideal reconstruction limit.
In contrast, the presence of multiple neutrinos
in the signal allows the distribution to extend
well beyond this kinematic endpoint.
The signal-to-background ratio consequently
increases from approximately $1.5\%$ at low
transverse masses to about $5\%$ at higher values.

\subsubsection{Four-lepton channel}
\label{subsubsec:4l_kinematics}

\begin{figure*}[!t]
    \centering
    \includegraphics[width=0.98\textwidth]
    {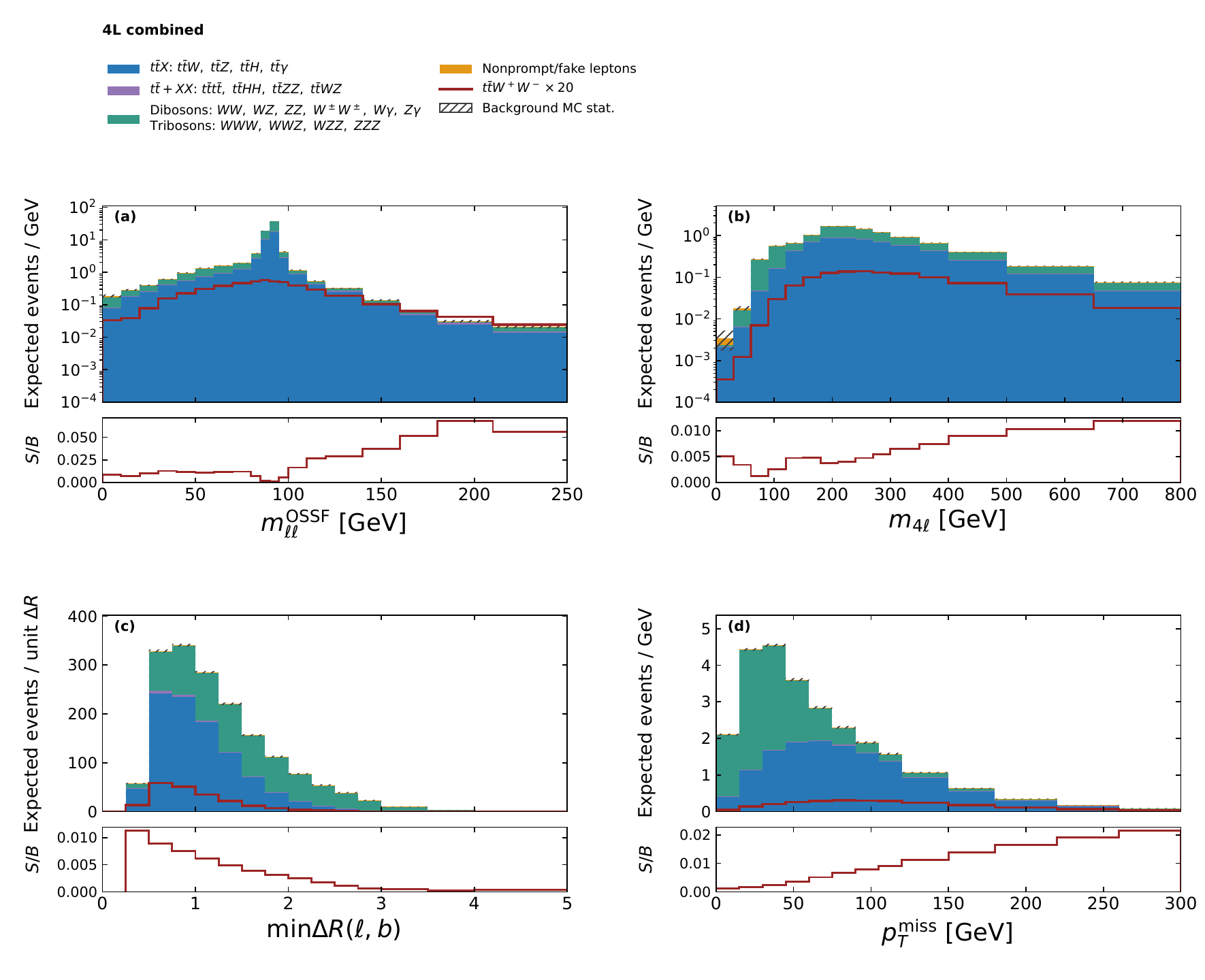}
    \caption{
    Expected signal and background distributions
    in the 4L signal region at
    $\sqrt{s}=13~\mathrm{TeV}$ and an integrated
    luminosity of $138~\mathrm{fb}^{-1}$:
    (a) $m_{\ell\ell}^{\mathrm{OSSF}}$,
    (b) $m_{4\ell}$,
    (c) $\min\Delta R(\ell,b)$, and
    (d) $p_T^{\mathrm{miss}}$.
    The upper panels in (a) and (b)
    are shown on a logarithmic scale.
    Event yields are normalized to the
    corresponding bin widths.
    The signal is scaled by a factor of 20
    for visibility, and the hatched bands
    indicate the background MC statistical
    uncertainties. The lower panels show
    the signal-to-background ratio ($S/B$)
    using the unscaled signal.
    }
    \label{fig:4l_combined_kinematics}
\end{figure*}

Figure~\ref{fig:4l_combined_kinematics}
presents the expected signal and background
distributions for four representative kinematic
observables in the 4L signal region.
Compared with the SS2L and 3L channels, the
requirement of four charged leptons substantially
reduces the contribution from processes involving
nonprompt or misidentified leptons.
The background composition is dominated by
$t\bar{t}X$, diboson, and triboson production,
with additional contributions from higher-multiplicity
top-quark processes.
The presence of genuine $Z$ bosons in several of
these backgrounds provides an important source
of discrimination against the
$t\bar{t}W^{+}W^{-}$ signal.

Among all possible OSSF lepton pairs, the pair
with an invariant mass closest to the nominal
$Z$-boson mass is selected.
The corresponding invariant mass,
$m_{\ell\ell}^{\mathrm{OSSF}}$, shown in
Fig.~\ref{fig:4l_combined_kinematics}(a),
exhibits a pronounced background peak around
the $Z$-boson mass.
Unlike the 3L channel, where the $Z$-boson mass
veto suppresses this resonant contribution,
the corresponding structure is retained in
the 4L channel.
The signal exhibits a broader, nonresonant
distribution, consistent with the charged leptons
originating predominantly from different
$W$-boson decays.
The signal-to-background ratio increases away
from the resonance region, reaching approximately
$7\%$ at dilepton invariant masses around
$200~\mathrm{GeV}$.
Although imposing a $Z$-boson mass veto could
improve the signal purity, a dedicated sensitivity
study shows that such a requirement reduces the
expected signal significance.
Consequently, no explicit $Z$-boson mass veto
is imposed in the 4L channel, allowing the
resonance information to be exploited directly
in the subsequent multivariate analysis.
Complementary information is provided by the
four-lepton invariant mass, $m_{4\ell}$, shown
in Fig.~\ref{fig:4l_combined_kinematics}(b),
which characterizes the combined kinematics
of the four selected leptons.
The signal exhibits a relatively enhanced
contribution at larger invariant masses,
reflecting differences in the production and
decay kinematics of the signal and background
processes.
The signal-to-background ratio reaches
approximately $1.2\%$ above $650~\mathrm{GeV}$.

The minimum angular separation between any
selected lepton and any $b$-tagged jet,
$\min\Delta R(\ell,b)$, shown in
Fig.~\ref{fig:4l_combined_kinematics}(c),
probes correlations between the leptonic and
hadronic components of the final state.
The signal exhibits a relatively enhanced
contribution at smaller angular separations,
consistent with the kinematic correlations
between leptons and bottom quarks originating
from leptonic top-quark decays.
In contrast, diboson and triboson production
becomes relatively more important at larger
angular separations.
The signal-to-background ratio decreases from
approximately $1.1\%$ at small angular separations
to below $0.1\%$ at larger values.
Additional discrimination is provided by the
missing transverse momentum,
$p_T^{\mathrm{miss}}$, shown in
Fig.~\ref{fig:4l_combined_kinematics}(d).
The signal contains multiple neutrinos from
leptonic $W$-boson decays, whereas background
processes such as $ZZ\rightarrow4\ell$ typically
contain little genuine missing transverse momentum.
This difference is reflected in the substantial
diboson and triboson background contribution
at low $p_T^{\mathrm{miss}}$.
The relative signal contribution increases
toward larger missing transverse momenta,
with the signal-to-background ratio reaching
approximately $2.2\%$ above $260~\mathrm{GeV}$.

The kinematic distributions examined in the three
multilepton channels reveal complementary differences
between the signal and background processes.
While the hadronic activity and transverse-momentum
scales provide important discriminating information
in the SS2L channel, the resonance structure,
invariant-mass distributions, and angular correlations
of the leptonic system become particularly relevant
in the 3L and 4L channels.
Additional information is provided by the correlations
between the leptonic and hadronic components of
the final state and by the missing transverse
momentum.
Despite the relative signal enhancement in specific
kinematic regions, substantial overlap between the
signal and background distributions persists.
These observations motivate the use of multivariate
discrimination techniques capable of exploiting
the combined information from individual reconstructed
objects, global event properties, and their
kinematic correlations.

\FloatBarrier


\section{Multivariate Signal--Background Discrimination}
\label{sec:ml}

The kinematic studies presented in the preceding
section demonstrate that, despite differences in
individual observables, substantial overlap between
the $t\bar{t}W^{+}W^{-}$ signal and Standard Model
backgrounds persists across the three multilepton
channels.
To exploit the complementary information contained
in reconstructed objects and their kinematic
correlations, three multivariate classification
approaches are investigated: a boosted decision
tree (BDT), a deep neural network (DNN), and a
physics-motivated hierarchical ParticleNet
architecture developed in this work.

\begin{figure*}[!t]
    \centering
    \includegraphics[width=0.98\textwidth]
    {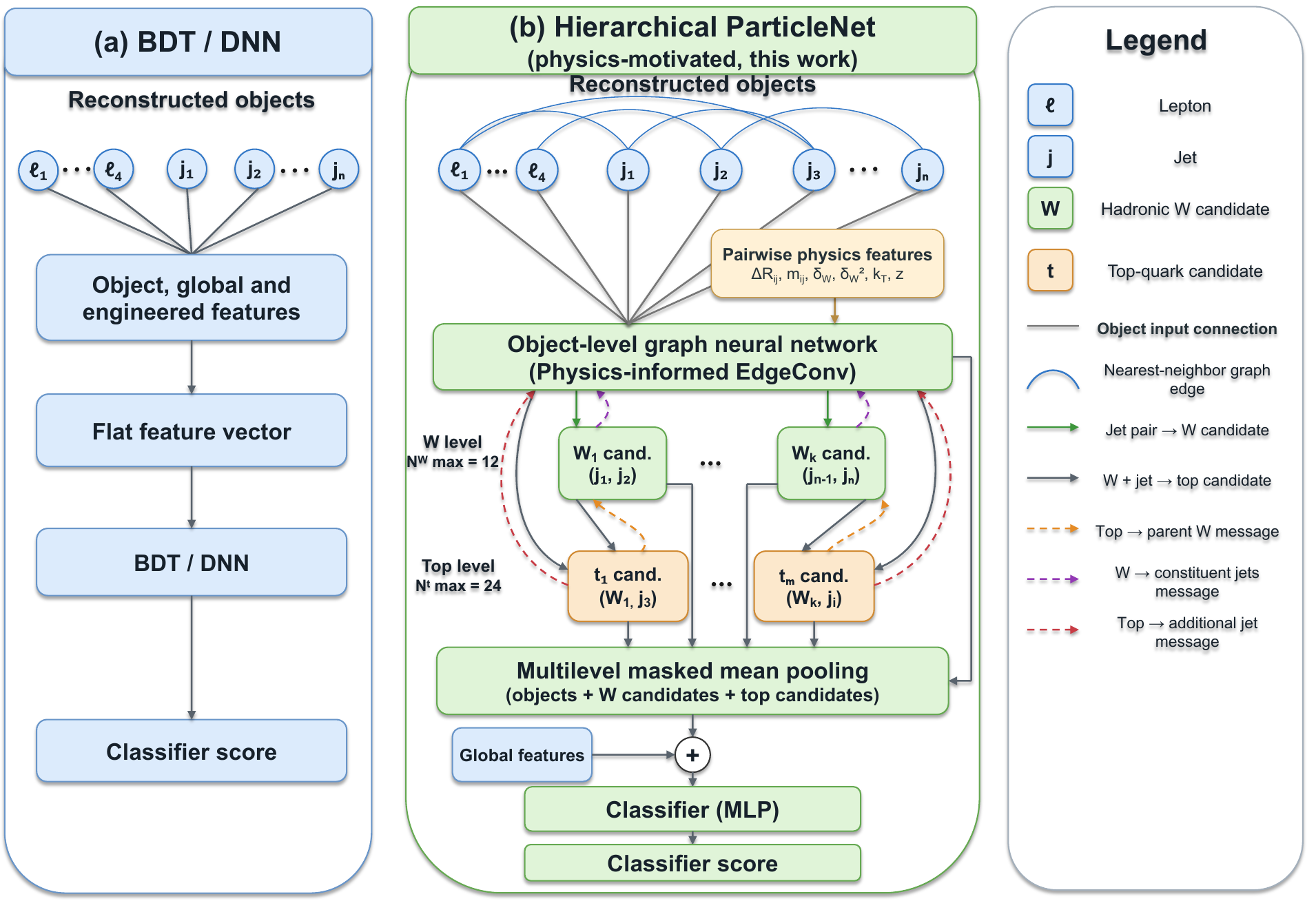}
  \caption{
Schematic comparison of event representations
based on (a) conventional BDT/DNN classifiers
and (b) the physics-motivated hierarchical ParticleNet
architecture developed in this work.
Solid blue curves represent nearest-neighbor
connections between reconstructed objects.
Solid gray lines indicate object inputs and,
together with green arrows, the construction
of hadronic $W$-boson and top-quark hypotheses.
The dashed orange, purple, and red arrows
represent hierarchical message passing from
top-quark candidates to their constituent $W$
candidates, from $W$ candidates to their
constituent jets, and from top-quark candidates
to their additional jets, respectively.
The proposed architecture incorporates explicit
pairwise physics features and retains up to
twelve $W$-boson and 24 top-quark hypotheses
per event.
The object-level and candidate-level representations
are combined through multilevel masked mean pooling.
}
    
    \label{fig:architecture_comparison}
\end{figure*}

Figure~\ref{fig:architecture_comparison} illustrates
the two approaches to event representation.
Conventional BDT and DNN classifiers operate on
fixed-length feature vectors constructed from
reconstructed-object properties and engineered
kinematic observables, whereas the proposed
hierarchical ParticleNet architecture builds on
the graph-based learning principles of
ParticleNet~\cite{ParticleNet} by explicitly
incorporating physics-motivated pairwise features
and intermediate hadronic $W$-boson and top-quark
hypotheses, motivated by the characteristic decay
topology of $t\bar{t}W^{+}W^{-}$ production.
The representations at the different hierarchical
levels are aggregated through multilevel masked
mean pooling and combined with global event
observables for the final signal--background
classification.
By retaining multiple competing resonance hypotheses
and enabling information exchange between composite
candidates and their constituent objects, the
architecture is designed to exploit the complex
kinematic correlations and combinatorial structure
of the final state.

The comparison investigates whether the incorporation
of physics-motivated hierarchical relationships
provides improved signal--background discrimination
relative to conventional classifiers based on
engineered observables.
All three classifiers are evaluated using the same
channel definitions, signal-region selections,
and simulated event samples, ensuring a consistent
basis for comparison.

\subsection{Common Event Representation}
\label{subsec:common_event_representation}

The input representations are constructed from
reconstructed leptons, jets, missing transverse
momentum, and global event observables.
Seven global quantities are considered: the scalar
sum of the transverse momenta of selected jets,
$H_T$; the corresponding scalar sum for selected
leptons, $L_T$; the total scalar transverse activity,
$S_T=H_T+L_T+p_T^{\mathrm{miss}}$; the missing
transverse momentum, $p_T^{\mathrm{miss}}$;
the jet multiplicity, $N_j$; the $b$-tagged jet
multiplicity, $N_b$; and the lepton multiplicity,
$N_\ell$.
Logarithmic transformations are applied to the
first four global observables.

The object-level representation accommodates up
to four leptons and eight jets.
Each reconstructed object is characterized by
eight features: $\log(1+p_T)$, pseudorapidity
$\eta$, $\sin\phi$, $\cos\phi$, $\log(1+m)$,
electric charge, a lepton-flavor identifier or
jet $b$-tagging discriminator, and an object-type
indicator.
The charge component is set to zero for jets.
Unused object slots are zero-padded, while the
global multiplicity observables retain the full
event-level counts, including objects beyond
the stored capacity.
The treatment of padded objects differs between
the flat-input classifiers and the hierarchical
ParticleNet architecture, as described below.

\subsection{Conventional Classifiers}
\label{subsec:classification_methods}

\paragraph{Boosted decision tree.}

Gradient-boosted decision trees (BDTs), implemented
using the XGBoost framework~\cite{XGBoost}, are employed
to discriminate $t\bar{t}W^{+}W^{-}$ signal events
from Standard Model backgrounds.
The BDT operates on a fixed-length feature vector
obtained by flattening the common global and
object-level representations and supplementing
them with reconstructed physics observables.
The baseline representation contains 103 input
components, comprising seven global observables
and eight features for each of the twelve object
slots.

To investigate the impact of additional
physics-motivated information, the baseline
representation is progressively extended.
The first extension introduces 38 reconstructed
observables describing dilepton kinematics,
lepton--missing-momentum and lepton--jet relationships,
hadronic $W$-boson and top-quark hypotheses,
reconstruction compatibility, and alternative jet
assignments, resulting in 141 input components.
A further 24 observables extend the representation
to 165 components, incorporating information on
reconstruction ambiguities, decay angles,
$b$-jet--lepton relationships, jet event shapes,
activity associated with unassigned jets,
Fox--Wolfram moments~\cite{FoxWolfram}, and the
dilepton stransverse mass ($M_{T2}$)~\cite{Lester:1999tx}.

For the 3L and 4L channels, the feature representation
is further extended by up to 24 observables
characterizing multilepton kinematics and
electroweak-boson decay topologies.
These include the number of OSSF lepton pairs,
reconstructed $Z$-boson candidate masses and
kinematics, their compatibility with the nominal
$Z$-boson mass, lepton transverse masses,
multilepton invariant masses and transverse
momenta, total lepton charge, and the reconstruction
of two disjoint OSSF pairs where applicable.
Availability indicators account for reconstruction
hypotheses that cannot be formed.

All engineered observables are constructed
exclusively from reconstructed event information,
without generator-level matching.
The reported feature counts represent the maximum
numbers of input components before channel- and
signal-region-specific feature exclusions.
Observables that are not applicable to a given
channel or signal region are excluded from the
corresponding input representation, reflecting
differences in lepton and jet multiplicities
and the availability of hadronic resonance
hypotheses.
For the final classifier comparisons, the SS2L
channel employs up to 165 input features, while
the 3L and 4L channels employ up to 189 input
features.
The input features are standardized using
statistics determined exclusively from the
training sample.

Independent BDT classifiers are trained for each
signal region within the SS2L, 3L, and 4L channels,
using the corresponding simulated event samples.
This strategy allows the decision boundaries to
adapt to differences in background composition,
jet and $b$-tagged jet multiplicities, and
reconstructed event topologies across the signal
regions.
Each classifier provides a continuous
signal-discrimination score for subsequent
statistical analysis.

\paragraph{Deep neural network.}

A deep neural network (DNN) based on fully connected
layers is employed as a complementary conventional
classifier.
The DNN employs the same pool of physics-motivated
input features as the BDT, with up to 165 input
features in the SS2L channel and up to 189 in the
3L and 4L channels.
To accommodate the shared backbone across signal
regions, a common fixed-length input representation
is maintained within each channel, with unavailable
observables assigned predefined default values.

The architecture consists of a shared fully
connected backbone with three hidden layers
containing 508, 256, and 128 neurons, followed
by region-specific classification heads.
Each head contains three additional hidden layers
with 64, 32, and 16 neurons, followed by a single
output neuron providing the signal-discrimination
score for the corresponding signal region.
The shared backbone extracts discriminating
information common to the signal regions within
a channel, while the region-specific heads allow
the classification to adapt to differences in
background composition, jet and $b$-tagged jet
multiplicities, and reconstructed event topologies.

Separate DNN models are trained for the SS2L,
3L, and 4L channels using the corresponding
channel-specific simulated event samples.
No trained parameters are transferred between
channels.
Within each channel, the shared backbone receives
gradient updates from events belonging to all
its signal regions, while each event contributes
to the classification loss of its associated
region-specific head.
This strategy allows the network to exploit
common discriminating features across signal
regions while retaining region-specific
classification capabilities.

\subsection{Physics-motivated Hierarchical ParticleNet}
\label{subsec:hierarchical_particlenet}

The production of a top-quark pair in association
with two additional $W$ bosons gives rise to complex
final-state topologies and substantial combinatorial
ambiguities in the assignment of reconstructed jets
to intermediate resonances.
While conventional classifiers encode such information
through engineered observables describing selected
jet combinations and their reconstruction compatibility,
the proposed architecture constructs pairwise and
composite-candidate quantities internally from
reconstructed objects.
Building on the graph-based learning principles
of ParticleNet, originally introduced for jet
tagging~\cite{ParticleNet}, the architecture extends
object-level graph learning through a hierarchical
representation of reconstructed objects, hadronic
$W$-boson hypotheses, and top-quark hypotheses.

A central feature of the proposed architecture is the
simultaneous retention of multiple competing resonance
hypotheses and the explicit propagation of information
between different hierarchical levels.
Rather than committing to a single reconstructed
decay configuration, the network exploits the ensemble
of candidate assignments through hierarchical message
passing between composite candidates and their
constituent objects.
The resulting representations are aggregated through
multilevel pooling, enabling the classifier to exploit
both object-level and resonance-level correlations
for event-level signal--background discrimination.

\paragraph{Object-level graph representation.}

The input representation consists of a
$12\times8$ object-feature tensor, a corresponding
Boolean validity mask, and seven global event
observables, as introduced in
Section~\ref{subsec:common_event_representation}.
Object standardization is performed using valid
training objects only, after which padded entries
are reset to zero.
The validity masks exclude padded objects from
neighborhood aggregation, object pooling, and
the construction of hadronic $W$-boson and
top-quark candidates.

The incorporation of explicit pairwise physics
observables into neural-network architectures
has been investigated in the context of
particle-based jet classification
~\cite{ParticleTransformer}.
The pairwise representation comprises six
physics-motivated features: the angular
separation $\Delta R_{ij}$, invariant mass
$m_{ij}$, the $W$-boson mass pull
$\delta_W=(m_{ij}-m_W)/\sigma_W$
and its squared value $\delta_W^2$ for
jet pairs, the relative transverse-momentum
scale $k_T=\min(p_{T,i},p_{T,j})\Delta R_{ij}$,
and the momentum-sharing fraction
$z=\min(p_{T,i},p_{T,j})/(p_{T,i}+p_{T,j})$.
These observables provide complementary
information on the angular separation,
invariant mass, resonance compatibility,
and transverse-momentum balance of
neighboring objects.
Logarithmic transformations and fixed
rescalings are applied where appropriate.
Invalid object pairs are excluded
through masking.

The network begins with a linear embedding of
the eight-dimensional object features into a
64-dimensional latent space, followed by two
sequential EdgeConv-like blocks
~\cite{DGCNN,ParticleNet} incorporating
pairwise physics observables.
For an object $i$ and its neighbor $j$, the
message representation is constructed as
\begin{equation}
\mathbf{m}_{ij}
=
\mathrm{MLP}
\left(
\left[
\mathbf{h}_i,\,
\mathbf{h}_j-\mathbf{h}_i,\,
\mathbf{e}_{ij}
\right]
\right),
\label{eq:object_message}
\end{equation}
where $\mathbf{h}_i$ and $\mathbf{h}_j$ are
64-dimensional object embeddings and
$\mathbf{e}_{ij}$ contains the six pairwise
physics observables.
The concatenation yields a 134-dimensional
input vector, which is processed by a
multilayer perceptron with dimensions
$134\rightarrow64\rightarrow64$,
using ReLU activation functions.
Up to four nearest valid neighbors are selected
for each object, and the resulting messages
are aggregated using a masked mean.
Neighbor selection is performed using the
standardized object coordinates, while the
pairwise physical observables are reconstructed
from the unstandardized inputs.
The neighborhood graph remains fixed between
the two graph-processing blocks.

\paragraph{Hierarchical resonance reconstruction.}

Following the object-level graph processing,
the network constructs hierarchical hadronic
$W$-boson and top-quark candidates.
The incorporation of intermediate particle
representations and the treatment of
combinatorial ambiguities in event reconstruction
have been investigated in several machine-learning
approaches~\cite{SPANet,Topograph,HyPER}.
In the proposed architecture, the hierarchical
candidate construction introduces physics-motivated
intermediate representations that connect
individual reconstructed jets to higher-level
resonance hypotheses for event-level
signal--background discrimination.
All distinct dijet combinations among the
available jet slots are considered, yielding
up to $\binom{8}{2}=28$ hadronic $W$-boson
hypotheses per event.
Combinations containing invalid or padded jet
slots are excluded using the corresponding
validity masks.
The valid hypotheses are ranked according to
\begin{equation}
\chi_W^2 =
\left(
\frac{m_{jj}-m_W}{\sigma_W}
\right)^2,
\label{eq:w_candidate_ranking}
\end{equation}
with $m_W=80.379~\mathrm{GeV}$ and
$\sigma_W=15~\mathrm{GeV}$.

Up to twelve $W$-boson hypotheses with the
smallest $\chi_W^2$ values are retained.
Each candidate is encoded using the embeddings
of its two constituent jets and six reconstructed
candidate observables through a multilayer
perceptron with dimensions
$134\rightarrow64\rightarrow64$.

Top-quark hypotheses are subsequently formed
by combining each retained $W$ candidate with
an additional distinct jet.
The hypotheses are ranked according to the
combined squared mass pulls,
\begin{equation}
\chi_t^2 =
\left(
\frac{m_{jj}-m_W}{\sigma_W}
\right)^2
+
\left(
\frac{m_{jjj}-m_t}{\sigma_t}
\right)^2,
\label{eq:top_candidate_ranking}
\end{equation}
where $m_t=172.5~\mathrm{GeV}$ and
$\sigma_t=25~\mathrm{GeV}$.
The mass scales $\sigma_W$ and $\sigma_t$
are fixed reconstruction-ranking parameters
rather than fitted detector resolutions.
Up to 24 top-quark hypotheses with the
smallest $\chi_t^2$ values are retained.
Each candidate is encoded using the parent
$W$ embedding, the additional jet embedding,
and seven reconstructed candidate observables
through a multilayer perceptron with dimensions
$135\rightarrow64\rightarrow64$.
No explicit $b$-tagging requirement is imposed
on the additional jet; its $b$-tagging
information is instead supplied as an input
feature.

The reconstructed candidates represent
jet-based kinematic hypotheses and are not
required to correspond to genuine hadronic
$W$-boson or top-quark decays.
This distinction is particularly relevant
in the multilepton channels, where several
or all of the $W$ bosons may decay leptonically.
The retention of multiple candidate assignments
allows the architecture to represent reconstruction
ambiguities without imposing a unique
interpretation of the observed event topology.

The maximum numbers of retained $W$-boson
and top-quark candidates are treated as
architectural hyperparameters.
Alternative candidate capacities are evaluated
using the expected signal significance obtained
from the statistical analysis of the classifier
output distributions.
The configuration retaining up to twelve
$W$-boson candidates and 24 top-quark candidates,
denoted W12--Top24, provides the highest expected
significance among the configurations investigated
and is therefore adopted for the final analysis.

\paragraph{Hierarchical message passing.}

Building on the general message-passing
framework for graph neural networks
~\cite{MPNN}, a hierarchical message-passing
stage is introduced to propagate information
from the composite resonance hypotheses
back to their constituent representations.
Information is first propagated from the top-quark
candidates to their parent $W$-boson candidates,
followed by propagation from the updated $W$
candidates to their constituent jets and from
the top candidates to their additional jets.
The messages are normalized by the corresponding
candidate multiplicities, and residual updates
are applied to the $W$-boson and object embeddings.
Invalid objects and candidates are excluded
using the corresponding validity masks.

This mechanism allows the representation of an
individual reconstructed jet to incorporate
information from multiple resonance hypotheses
in which it participates.
Consequently, the object-level representations
are refined using information associated with
higher-level kinematic configurations, extending
the learning process beyond local pairwise
correlations.

\paragraph{Event representation and classification.}

The hierarchical representations are aggregated
using masked mean pooling over the valid object,
$W$-boson candidate, and top-quark candidate
embeddings.
This procedure produces three 64-dimensional
representations while accounting for the variable
numbers of reconstructed objects and valid
resonance hypotheses in each event.

The three pooled representations are concatenated
with the seven global event observables, forming
a 199-dimensional event representation.
A fully connected classification head with
dimensions $199\rightarrow64\rightarrow1$
produces the final event logit, which is
transformed into a signal-discrimination score
using a sigmoid function.
The same object representation, graph construction,
hierarchical candidate reconstruction, and
pooling strategy are employed across the SS2L,
3L, and 4L channels.

The input representations of the three classification
methods are summarized in Table~\ref{tab:input_features}.
While the BDT and DNN rely on explicitly engineered
kinematic observables, the hierarchical ParticleNet
constructs pairwise and composite-candidate quantities
internally and explicitly models the relationships
between reconstructed objects and resonance hypotheses.
The approaches therefore differ not only in their
input dimensionality but also in how the kinematic
and topological information is represented and
exploited during the learning process.

\begin{table*}[t]
\centering
\caption{
Comparison of the input representations employed
by the BDT, DNN, and hierarchical ParticleNet
classifiers.
For the BDT and DNN, the reported feature counts
represent the maximum input dimensions before
channel- and signal-region-specific exclusions,
where applicable.
The hierarchical ParticleNet constructs pairwise
and composite-candidate features internally,
retaining a maximum of 12 $W$-boson and 24
top-quark candidates per event.
}
\label{tab:input_features}

\renewcommand{\arraystretch}{1.35}
\setlength{\tabcolsep}{4pt}

\begin{tabularx}{\textwidth}
{@{}Xccc>{\centering\arraybackslash}p{0.23\textwidth}@{}}
\toprule

Feature category
& \multicolumn{3}{c}{BDT / DNN}
& \shortstack{Hierarchical\\ParticleNet} \\

\cmidrule(lr){2-4}
& SS2L & 3L & 4L & All channels \\

\midrule

Global event observables
& 7 & 7 & 7 & 7 \\

Object-level features
& 96 & 96 & 96 & $12\times8$ \\

Reconstructed kinematic observables
& 38 & 38 & 38 & -- \\

Extended event-topology observables
& 24 & 24 & 24 & -- \\

Additional multilepton observables
& -- & 24 & 24 & -- \\

\midrule

Total direct input features
& 165 & 189 & 189 & 103 \\

Object-validity mask
& -- & -- & -- & 12 \\

\midrule

\multicolumn{5}{@{}l}{
Internally constructed graph and candidate features
} \\

\addlinespace[2pt]

Pairwise physics observables
& -- & -- & -- & 6 per pair \\

$W$-candidate observables
& -- & -- & -- & 6 per candidate \\

Top-quark candidate observables
& -- & -- & -- & 7 per candidate \\

\bottomrule
\end{tabularx}
\end{table*}

\subsection{Training and Validation}
\label{subsec:training_validation}

The BDT, DNN, and hierarchical ParticleNet
classifiers are trained using simulated
$t\bar{t}W^{+}W^{-}$ signal and Standard Model
background events satisfying the corresponding
signal-region selections.
Within each lepton-multiplicity channel, all
eligible lepton-flavor combinations are included
in a common training sample, increasing the
available training statistics while allowing
the classifiers to exploit discrimination
patterns across different lepton flavors.

Independent BDT classifiers are trained for
each signal region without parameter sharing.
For the DNN, a common backbone is trained
using events from the signal regions within
each channel, with each event contributing
to the classification loss of its corresponding
region-specific head.
The hierarchical ParticleNet employs a single
classifier for each lepton-multiplicity channel,
with its output evaluated separately in the
corresponding signal regions.
No trained parameters are transferred between
the SS2L, 3L, and 4L channels.

An out-of-fold (OOF) evaluation procedure is
employed to exploit the full simulated event
sample while maintaining independence between
training and evaluation at the event level.
The events are partitioned into nonoverlapping
folds, and for each fold the classifiers are
trained using events from the remaining folds.
Predictions are subsequently obtained for the
excluded fold.
This procedure is repeated until every event
has received a prediction from a model that
was not trained on that event.
The resulting OOF predictions are used to
evaluate the discrimination performance and
construct the signal and background
classifier-output distributions for the
subsequent statistical analysis.
The event selections, process labels, and
physical event weights are preserved throughout
the evaluation, ensuring consistent comparisons
between the classification methods.

\subsection{Classifier Performance}
\label{subsec:classifier_performance}

\begin{figure*}[!t]
    \centering
    \includegraphics[width=\textwidth]
    {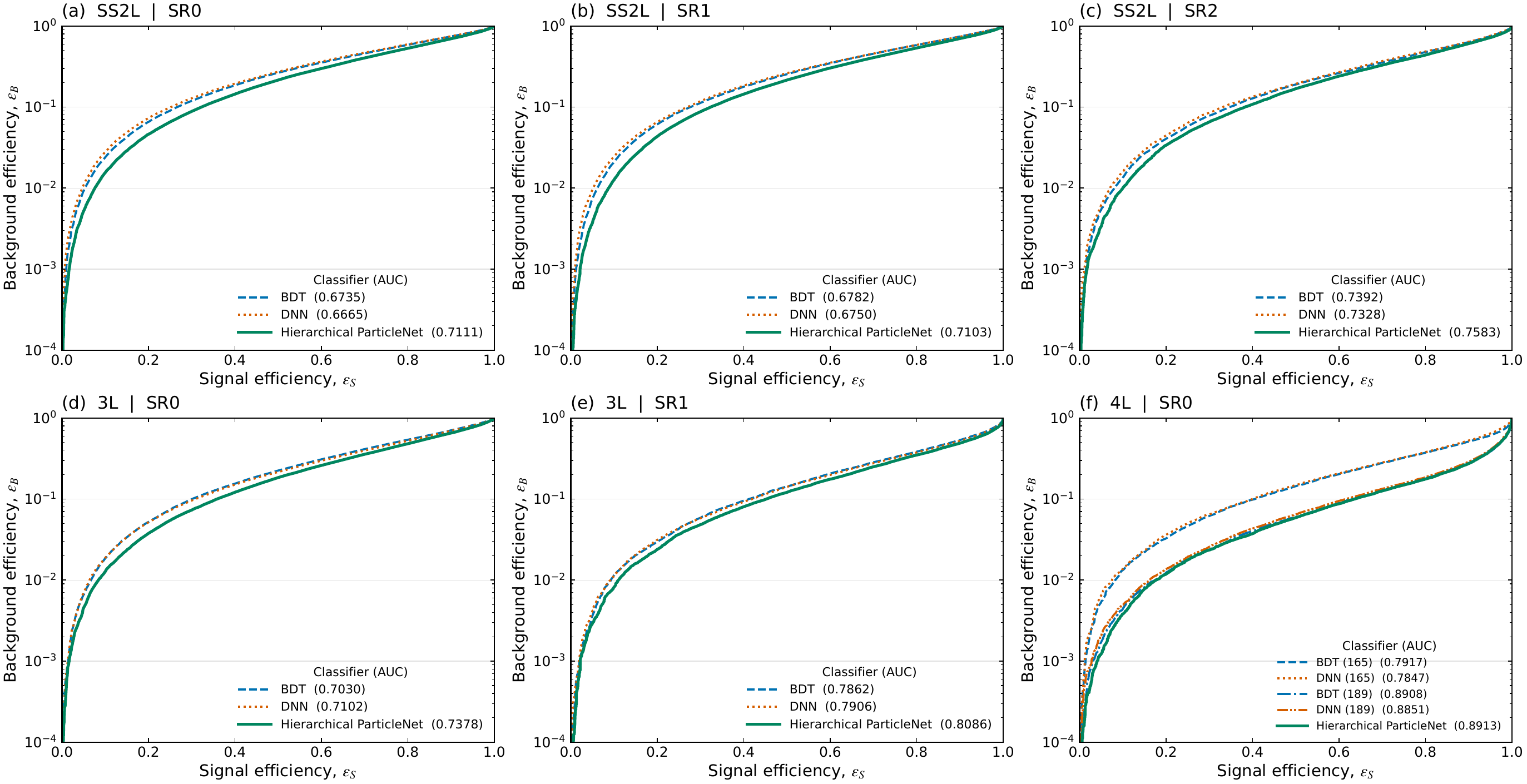}
    \caption{
    Receiver operating characteristic (ROC) curves
    for the BDT, DNN, and hierarchical ParticleNet
    classifiers across the six signal regions:
    (a)--(c) SS2L SR0--SR2,
    (d)--(e) 3L SR0--SR1, and
    (f) 4L SR0.
    The background efficiency $\epsilon_B$ is shown
    as a function of the signal efficiency
    $\epsilon_S$, with a logarithmic scale on
    the vertical axis.
    The corresponding area under the ROC curve
    (AUC) is indicated in parentheses.
    For the 4L channel, the BDT and DNN results
are shown for both the baseline (165-feature)
and extended (189-feature) configurations.
All ROC curves are evaluated using absolute
    Monte Carlo event weights.
    }
    \label{fig:roc_all_channels}
  \end{figure*}

The discrimination performance of the BDT,
DNN, and hierarchical ParticleNet classifiers
is evaluated using receiver operating
characteristic (ROC) curves across the six
signal regions.
Figure~\ref{fig:roc_all_channels} presents
the background efficiency, $\varepsilon_{\mathrm{B}}$,
as a function of the signal efficiency,
$\varepsilon_{\mathrm{S}}$, with lower background
efficiency indicating stronger discrimination
at a fixed signal efficiency.
The efficiencies are calculated using absolute
Monte Carlo event weights.

In the SS2L channel,
Fig.~\ref{fig:roc_all_channels}(a)--(c),
the BDT and DNN exhibit comparable discrimination
performance, while the hierarchical ParticleNet
consistently achieves stronger discrimination.
Relative to the best-performing conventional
classifier in each signal region, the hierarchical
ParticleNet provides absolute improvements in
the area under the ROC curve (AUC) of approximately
$0.019$--$0.038$.
A similar behavior is observed in the 3L channel,
Fig.~\ref{fig:roc_all_channels}(d)--(e),
where the corresponding AUC improvements range
from approximately $0.018$ to $0.028$.
These results demonstrate the potential of
structured event representations for signal--background
discrimination across final states with different
lepton and jet multiplicities.

The 4L channel,
Fig.~\ref{fig:roc_all_channels}(f),
exhibits a pronounced dependence on the input
feature representation.
Extending the BDT and DNN representations from
165 to 189 features increases their AUC values
from approximately $0.79$ to $0.89$.
This improvement highlights the importance of
multilepton-specific observables, particularly
those associated with the leptonic resonance
structure discussed in
Section~\ref{subsubsec:4l_kinematics}.
The hierarchical ParticleNet achieves comparable
discrimination, with an AUC of approximately
$0.89$, without explicitly incorporating these
additional engineered observables.
This indicates that relevant multilepton
kinematic correlations can be learned directly
from the reconstructed-object representation.

Overall, the hierarchical ParticleNet achieves
improved discrimination in the SS2L and 3L
signal regions and comparable performance to
the extended conventional classifiers in the
4L channel.
Although the ROC curves characterize the
discrimination performance of the classifiers,
the expected signal sensitivity also depends
on the predicted event yields, classifier-output
distributions, and associated uncertainties.
The sensitivity to $t\bar{t}W^{+}W^{-}$ production
is therefore evaluated through the binned
statistical analysis described in the following
subsection.

\FloatBarrier

\subsection{Statistical Analysis and Expected Significance}
\label{subsec:expected_significance}

The expected sensitivity to
$t\bar{t}W^{+}W^{-}$ production is evaluated
using a binned profile-likelihood approach based
on the classifier-output distributions.
The likelihood function is constructed as
\begin{equation}
\mathcal{L}(\mu,\boldsymbol{\theta}) =
\prod_{c=1}^{N_{\mathrm{SR}}}
\prod_{i=1}^{N_c}
\operatorname{Pois}
\left(
n_{ci}\mid
\mu s_{ci}(\boldsymbol{\theta})
+b_{ci}(\boldsymbol{\theta})
\right)
\prod_k \pi_k(\theta_k),
\label{eq:statistical_likelihood}
\end{equation}
where $c$ denotes the signal region and $i$
the classifier-score bin within that region.
The quantities $n_{ci}$, $s_{ci}$, and $b_{ci}$
represent the event count, expected signal yield,
and expected total background yield, respectively.
The signal-strength parameter $\mu$ scales the
signal contribution relative to the nominal SM
prediction, while $\boldsymbol{\theta}$ denotes
the nuisance parameters associated with uncertainties
in the predicted event yields and distributions. The terms
$\pi_k(\theta_k)$ encode the auxiliary constraints on the nuisance parameters.

The expected discovery significance is evaluated
using the profile-likelihood ratio test
statistic~\cite{Cowan2011},
\begin{equation}
q_0 =
-2\ln
\frac{
\mathcal{L}(0,\hat{\hat{\boldsymbol{\theta}}}_0)
}{
\mathcal{L}(\hat{\mu},\hat{\boldsymbol{\theta}})
},
\label{eq:discovery_test_statistic}
\end{equation}
where $\hat{\mu}$ and $\hat{\boldsymbol{\theta}}$
are the maximum-likelihood estimates of the
signal strength and nuisance parameters,
respectively, with $\hat{\mu}\geq0$.
The conditional estimates
$\hat{\hat{\boldsymbol{\theta}}}_0$ are obtained
under the background-only hypothesis.
The median expected significance is calculated
using the signal-plus-background Asimov dataset
constructed under the nominal SM signal hypothesis
($\mu=1$).
Within the asymptotic approximation, the expected
significance is given by
\begin{equation}
Z_{\mathrm{exp}}=\sqrt{q_{0,A}},
\label{eq:expected_significance}
\end{equation}
where $q_{0,A}$ denotes the value of the discovery
test statistic evaluated using the Asimov dataset.

The statistical calculations are performed using
the CMS Combine framework~\cite{CMS_Combine},
with an identical statistical procedure applied
to the BDT, DNN, and hierarchical ParticleNet
classifiers.
The expected significance is evaluated for the
individual signal regions, the lepton-multiplicity
channels, and their full combination.
The combined likelihood incorporates the
statistically independent signal regions with
a common signal-strength parameter.
The statistical-only results account for Poisson
fluctuations in the event counts while fixing
the signal and background predictions to their
nominal values, neglecting uncertainties arising
from finite Monte Carlo sample sizes and
systematic effects.

\begin{figure*}[!t]
    \centering
    \includegraphics[
    width=\textwidth,
    height=0.72\textheight,
    keepaspectratio
]{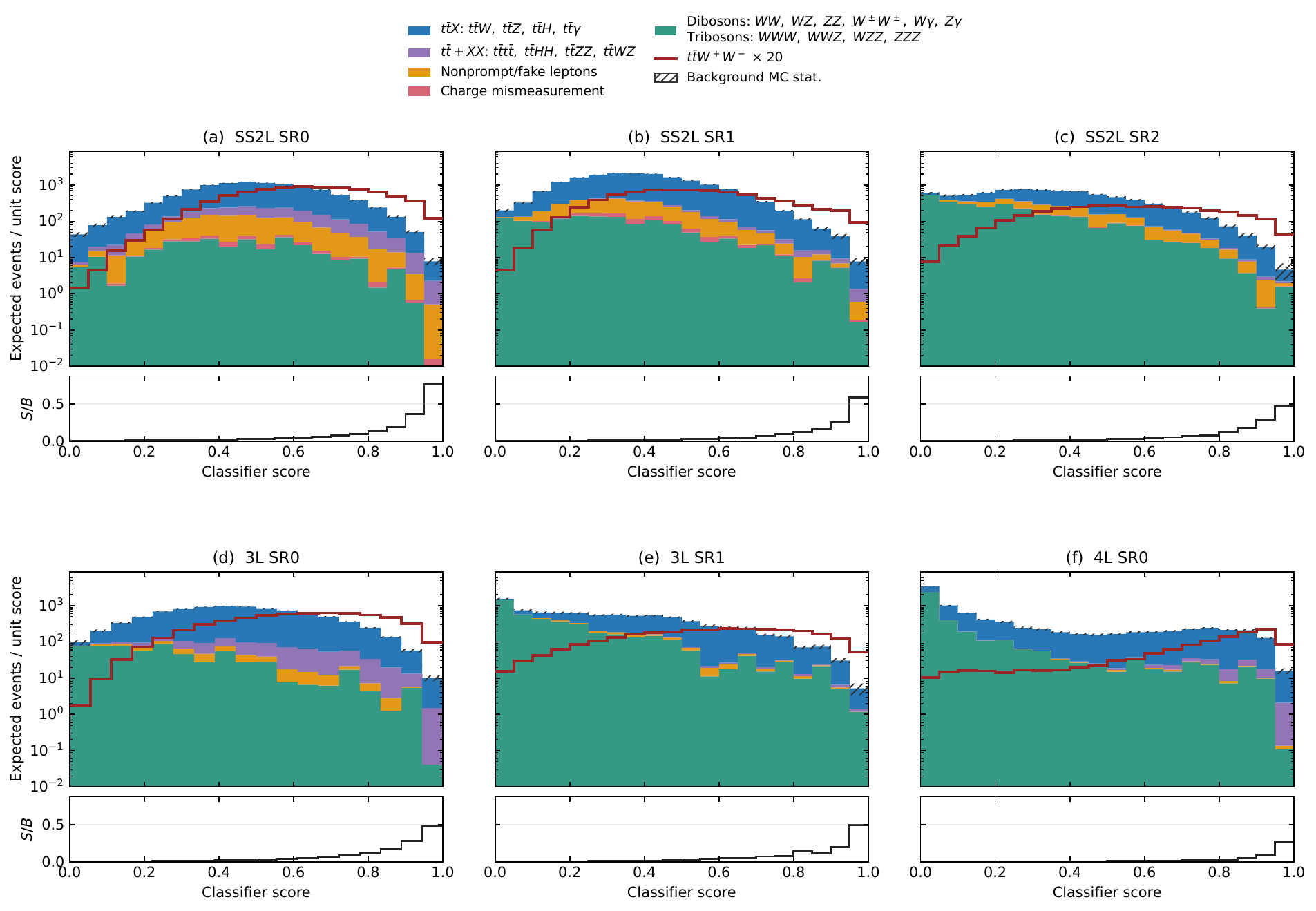}

    \caption{
    Hierarchical ParticleNet classifier-output
    distributions for the six Run 2 signal
    regions at $\sqrt{s}=13~\mathrm{TeV}$
    and $\mathcal{L}=138~\mathrm{fb}^{-1}$.
    The stacked histograms represent the
    expected background contributions,
    while the signal is scaled by a factor
    of 20 for visibility.
    Hatched bands indicate the background
    Monte Carlo statistical uncertainties.
    The lower panels show the signal-to-background
    ratio calculated using the unscaled signal.
    }
    \label{fig:score_run2}
\end{figure*}

Figure~\ref{fig:score_run2} presents the
hierarchical ParticleNet classifier-output
distributions for the six Run 2 signal regions.
The distributions exhibit increasing signal
enrichment toward higher classifier scores,
as reflected in the corresponding
signal-to-background ratios.
Top-associated processes constitute the dominant
background contribution over much of the
discriminant range, with the relative contributions
of other background processes varying across
the signal regions.
The separation between signal and background
is particularly pronounced in the 4L channel,
where the background contributions are concentrated
toward lower classifier scores.
The full binned classifier-output distributions
are employed in the statistical analysis, allowing
the likelihood to exploit differences in both
event yields and signal-to-background ratios
across the discriminant range rather than relying
on a single classifier-score threshold.

The statistical-only expected significances
for Run~2, Run~3, and their combination are
summarized in Table~\ref{tab:combined_significance}.
The Run~2 analysis corresponds to an integrated
luminosity of $138~\mathrm{fb}^{-1}$ at
$\sqrt{s}=13~\mathrm{TeV}$, while the Run~3
analysis employs dedicated simulated samples at
$\sqrt{s}=13.6~\mathrm{TeV}$, normalized to an
integrated luminosity of $355~\mathrm{fb}^{-1}$.
Under statistical-only conditions, the Asimov
discovery test statistics of the two statistically
independent datasets are additive.
Their expected significances are therefore
combined in quadrature.
\begin{table}[!t]
    \centering

    \caption{
    Statistical-only expected discovery significance,
    $Z_{\mathrm{exp}}$, for the individual
    lepton-multiplicity channels and their combination
    for Run 2 ($138~\mathrm{fb}^{-1}$ at
    $\sqrt{s}=13~\mathrm{TeV}$),
    Run 3 ($355~\mathrm{fb}^{-1}$ at
    $\sqrt{s}=13.6~\mathrm{TeV}$),
    and their combined analysis.
    ParticleNet denotes the proposed hierarchical
    ParticleNet architecture.
    }

    \label{tab:combined_significance}

    \renewcommand{\arraystretch}{1.25}
    \setlength{\tabcolsep}{9pt}

    \begin{tabular}{llccc}
        \toprule
        Channel & Classifier
        & Run 2 & Run 3 & Run 2+3 \\
        \midrule

        SS2L
        & BDT         & 1.566 & 2.930 & 3.322 \\
        & DNN         & 1.504 & 2.816 & 3.192 \\
        & ParticleNet & \textbf{1.778}
                      & \textbf{3.322}
                      & \textbf{3.767} \\
        \midrule

        3L
        & BDT         & 1.194 & 2.224 & 2.524 \\
        & DNN         & 1.188 & 2.217 & 2.515 \\
        & ParticleNet & \textbf{1.298}
                      & \textbf{2.424}
                      & \textbf{2.750} \\
        \midrule

        4L
        & BDT         & 0.375 & 0.696 & 0.790 \\
        & DNN         & 0.356 & 0.661 & 0.750 \\
        & ParticleNet & \textbf{0.385}
                      & \textbf{0.712}
                      & \textbf{0.809} \\
        \midrule

        Combined
        & BDT         & 2.004 & 3.744 & 4.246 \\
        & DNN         & 1.949 & 3.644 & 4.133 \\
        & ParticleNet & \textbf{2.235}
                      & \textbf{4.173}
                      & \textbf{4.734} \\
        \bottomrule
    \end{tabular}
\end{table}
The hierarchical ParticleNet consistently achieves
the highest expected significance among the
classifiers considered across all three
lepton-multiplicity channels and both data-taking
periods.
The improvement is most pronounced in the SS2L
channel, where the more complex hadronic final
state provides substantial opportunities for
exploiting correlations among reconstructed objects
and intermediate resonance hypotheses.
Combining the two data-taking periods yields a
statistical-only expected significance of
$4.73\sigma$ for the hierarchical ParticleNet,
corresponding to improvements of approximately
$11.5\%$ and $14.5\%$ relative to the BDT and
DNN, respectively.
Under statistical-only conditions, the improvement
relative to the BDT is equivalent to an increase
of approximately $24\%$ in integrated luminosity,
assuming unchanged signal and background
compositions and selection efficiencies.

The SS2L channel provides the dominant contribution
to the combined sensitivity of the hierarchical
ParticleNet analysis, accounting for approximately
$63\%$ of the squared statistical significance,
followed by the 3L and 4L channels with contributions
of approximately $34\%$ and $3\%$, respectively.
Despite exhibiting the strongest signal--background
discrimination in terms of ROC AUC, the 4L channel
provides a smaller contribution to the overall
sensitivity because of its limited expected signal
yields.
The 3L channel, in contrast, provides a substantial
complementary contribution to the sensitivity of
the SS2L analysis.
These results establish the statistical-only
sensitivity under the adopted simulation and
luminosity assumptions and demonstrate the
potential benefits of structured event
representations for rare-process searches.
The impact of finite Monte Carlo sample statistics
and background-normalization uncertainties is
investigated in
Section~\ref{subsec:uncertainty_impact}.

\FloatBarrier

\subsection{Impact of Background Uncertainties on Expected Sensitivity}
\label{subsec:uncertainty_impact}

The statistical-only expected significances presented
in the preceding subsection provide a common reference
for comparing the performance of the BDT, DNN, and
hierarchical ParticleNet classifiers.
In an experimental analysis, however, the achievable
sensitivity also depends on systematic uncertainties
affecting the normalization and shape of the signal
and background predictions, together with their
associated nuisance-parameter correlations.
A comprehensive treatment requires dedicated
systematic variations and experiment-specific
inputs, which are beyond the scope of the present
phenomenological study.
Instead, illustrative background-normalization
uncertainties are introduced to investigate the
dependence of the relative classifier performance
on their magnitude and correlation structure.

Within the statistical framework described in
Section~\ref{subsec:expected_significance},
background-normalization uncertainties are modeled
using log-normal nuisance parameters, while finite
Monte Carlo statistical uncertainties in both
signal and background templates are accounted for
through bin-by-bin nuisance parameters.
Four background-normalization correlation
configurations are considered, as summarized in
Table~\ref{tab:uncertainty_models}.
These configurations differ in whether the
normalization uncertainties are correlated across
background categories and signal regions.
In all configurations, each normalization nuisance
parameter is fully correlated across the
classifier-score bins of the affected templates.
The same relative normalization uncertainty
$\delta_B$ is assigned to each background-normalization
nuisance parameter within a given configuration.

Although independent normalization variations of
individual background categories can modify the
shape of the total background distribution,
no explicit systematic shape variations of the
individual process templates or signal-normalization
uncertainties are introduced.
Furthermore, different correlation assumptions
lead to different effective uncertainties on the
total background prediction and different
degrees of flexibility in the profile-likelihood
fit.
The four configurations therefore represent
alternative uncertainty prescriptions rather
than an ordered sequence of increasingly
conservative assumptions.

\begin{table}[t]
\centering
\caption{
Background-normalization uncertainty configurations
considered for the combined Run~2 signal regions.
The number of normalization nuisance parameters
is given for nonzero values of $\delta_B$.
In all configurations, normalization uncertainties
are fully correlated across the classifier-score
bins of the affected templates.
}
\label{tab:uncertainty_models}

\renewcommand{\arraystretch}{1.25}
\setlength{\tabcolsep}{6pt}

\begin{tabular}{lccc}
\toprule
Configuration
& Background
& Signal
& Number of \\
& categories
& regions
& nuisances \\
\midrule

A -- Global
& Correlated
& Correlated
& 1 \\

B -- Process-dependent
& Uncorrelated
& Correlated
& 10 \\

C -- SR-dependent
& Correlated
& Uncorrelated
& 6 \\

D -- Process- and SR-dependent
& Uncorrelated
& Uncorrelated
& 57 \\

\bottomrule
\end{tabular}
\end{table}

\begin{figure*}[!t]
\centering
\includegraphics[
width=0.95\textwidth
]{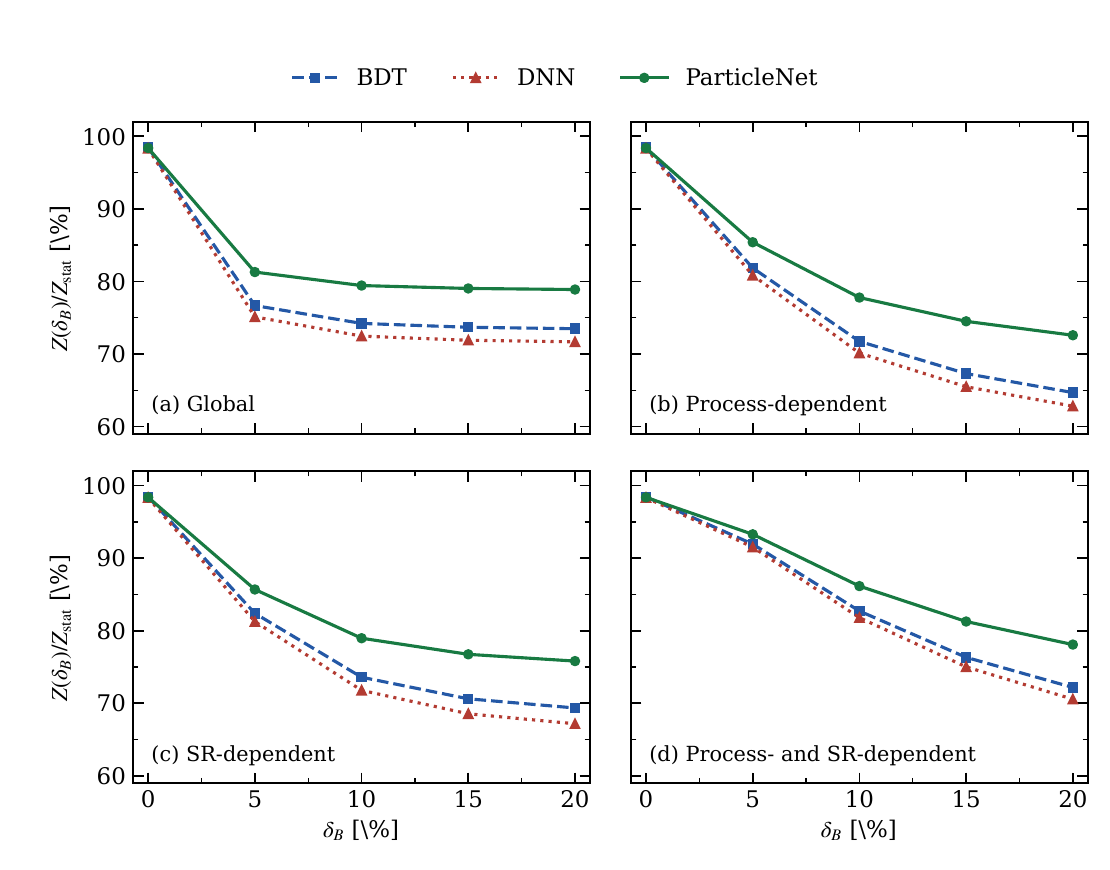}
\caption{
Significance retention as a function of the
assumed relative background-normalization
uncertainty for the combined Run~2 signal regions
at $\sqrt{s}=13~\mathrm{TeV}$ and an integrated
luminosity of $\mathcal{L}=138~\mathrm{fb}^{-1}$.
The four panels correspond to the
(a) global, (b) process-dependent,
(c) signal-region-dependent, and
(d) process- and signal-region-dependent
normalization uncertainty configurations
defined in Table~\ref{tab:uncertainty_models}.
Finite Monte Carlo statistical uncertainties
are included throughout the scan.
The retention is normalized to the statistical-only
expected significance of the corresponding classifier.
}
\label{fig:uncertainty_robustness}
\end{figure*}

For each classifier, the significance retention
is defined as
\begin{equation}
R(\delta_B) =
\frac{Z(\delta_B)}{Z_{\mathrm{stat}}},
\label{eq:significance_retention}
\end{equation}
where $Z_{\mathrm{stat}}$ denotes the statistical-only
expected significance and $Z(\delta_B)$ is the
expected significance obtained in the presence of
finite Monte Carlo statistical uncertainties and
an assumed relative background-normalization
uncertainty $\delta_B$.
The statistical-only scenario defines a reference
retention of 100\%.
At $\delta_B=0$, finite Monte Carlo statistical
uncertainties remain included, allowing their
impact to be evaluated independently of the
background-normalization uncertainty.
For the combined Run~2 signal regions, these
uncertainties reduce the expected significance
by less than $2\%$ for all three classifiers,
indicating a small and comparable impact of
the finite simulated sample sizes.
The relative background-normalization uncertainty
is subsequently varied from 0\% to 20\% in
increments of 5\% for each correlation configuration,
with finite Monte Carlo statistical uncertainties
included throughout the scan.
The resulting significance retention is illustrated
in Fig.~\ref{fig:uncertainty_robustness}.

To quantify the impact of the different uncertainty
configurations on the relative classifier performance,
the expected significances are compared using
the BDT as a common reference.
The relative differences are summarized in
Table~\ref{tab:uncertainty_improvement}
for the statistical-only scenario, the scenario
including only finite Monte Carlo statistical
uncertainties in addition to event-count fluctuations,
and each background-normalization correlation
configuration at $\delta_B=20\%$.
Under statistical-only conditions, the hierarchical
ParticleNet achieves relative improvements in
expected significance of approximately 12\% and
15\% over the BDT and DNN, respectively.
These improvements remain essentially unchanged
when finite Monte Carlo statistical uncertainties
alone are included.
As shown in Fig.~\ref{fig:uncertainty_robustness},
the hierarchical ParticleNet retains a larger
fraction of its statistical-only significance
than either conventional classifier for all four
correlation configurations and all nonzero
background-normalization uncertainties considered.
The advantage of the hierarchical ParticleNet
is therefore twofold: it achieves a higher
statistical-only expected significance and exhibits
a smaller relative degradation in sensitivity
under the investigated background-normalization
uncertainties.
The improved significance retention is consistent
with a more effective separation of signal and
background contributions across the classifier-output
distributions, which can reduce the degeneracy
between the signal strength and background-normalization
nuisance parameters in the profile-likelihood fit.
The combination of higher statistical-only sensitivity
and greater significance retention enhances the
relative advantage over the conventional classifiers.
At $\delta_B=20\%$, the relative improvements
range from approximately 20\% to 25\% over
the BDT and from 26\% to 33\% over the DNN
across the investigated correlation configurations.
Although the magnitude of the improvement depends
on the assumed uncertainty model, the ordering
of the classifiers remains unchanged.

\begin{table}[t]
\centering
\caption{
Relative differences in expected significance
with respect to the BDT reference for the
combined Run~2 signal regions under different
uncertainty assumptions.
The relative differences are calculated as
$(Z_X/Z_{\mathrm{BDT}}-1)\times100\%$,
where $X$ denotes the corresponding classifier.
Configurations A--D include finite Monte Carlo
statistical uncertainties and a relative
background-normalization uncertainty of 20\%.
}
\label{tab:uncertainty_improvement}

\renewcommand{\arraystretch}{1.25}
\setlength{\tabcolsep}{8pt}

\begin{tabular}{lccc}
\toprule
Uncertainty configuration
& BDT
& DNN
& ParticleNet \\
\midrule

Statistical only
& 0.0\% & $-2.7\%$ & $+11.5\%$ \\

MC statistical only
& 0.0\% & $-2.9\%$ & $+11.4\%$ \\

\midrule

A -- Global
& 0.0\% & $-5.2\%$ & $+19.7\%$ \\

B -- Process-dependent
& 0.0\% & $-5.6\%$ & $+25.1\%$ \\

C -- SR-dependent
& 0.0\% & $-5.8\%$ & $+21.9\%$ \\

D -- Process- and SR-dependent
& 0.0\% & $-5.0\%$ & $+20.6\%$ \\

\bottomrule
\end{tabular}
\end{table}

These results indicate that the sensitivity
advantage of the hierarchical ParticleNet is
not specific to a particular background-normalization
correlation assumption.
A similar qualitative behavior is observed in
the Run~3 analysis, suggesting that this advantage
may also persist in the combined Run~2 and Run~3
analysis.
A quantitative evaluation of the combined
sensitivity under background uncertainties
requires additional assumptions regarding the
correlations of systematic uncertainties across
the two data-taking periods and is not pursued
here.
A comprehensive assessment of the classifier
performance under source-specific normalization
and shape variations of both signal and background
predictions is left for future experimental studies.
\FloatBarrier

\subsection{Projected Sensitivity at the HL-LHC}
\label{subsec:hllhc_projection}

The potential sensitivity to
$t\bar{t}W^{+}W^{-}$ production at the
High-Luminosity LHC (HL-LHC) is investigated
for proton-proton collisions at a center-of-mass
energy of $\sqrt{s}=14~\mathrm{TeV}$ and an
integrated luminosity of
$\mathcal{L}=3~\mathrm{ab}^{-1}$.
Unlike the Run~2 and Run~3 analyses, which
employ dedicated simulated samples and
classifier training, the HL-LHC projection
is based on an extrapolation of the Run~2
classifier-output distributions.
The expected signal and background yields
are rescaled to account for the target
integrated luminosity and the assumed
increase in production cross sections
at 14~TeV.
The extrapolation assumes unchanged event
selection efficiencies and classifier-output
shapes, without explicitly modeling potential
changes in detector performance, pileup
conditions, and object reconstruction at
the HL-LHC.

The projected statistical-only expected
significances for the individual
lepton-multiplicity channels and their
combination are summarized in
Table~\ref{tab:hllhc_significance}.
The projected results exhibit the same
relative ordering of the classifiers as
observed in the Run~2 and Run~3 analyses.
The hierarchical ParticleNet achieves a
combined statistical-only expected
significance of approximately $13.1\sigma$,
corresponding to relative improvements of
approximately 11\% and 14\% over the BDT
and DNN, respectively.
The SS2L channel remains the dominant
contributor to the projected sensitivity,
while the inclusion of the 3L and 4L
channels provides complementary sensitivity.

\begin{table}[t]
\centering
\caption{
Projected statistical-only expected discovery
significance for $t\bar{t}W^{+}W^{-}$ production
at the HL-LHC for $\sqrt{s}=14~\mathrm{TeV}$
and $\mathcal{L}=3~\mathrm{ab}^{-1}$.
The results are obtained by extrapolating
the Run~2 classifier-output distributions.
}
\label{tab:hllhc_significance}

\renewcommand{\arraystretch}{1.25}
\setlength{\tabcolsep}{12pt}

\begin{tabular}{lccc}
\toprule
Channel
& BDT
& DNN
& ParticleNet \\
\midrule

SS2L
& 9.214 & 8.857 & \textbf{10.441} \\

3L
& 6.994 & 6.972 & \textbf{7.620} \\

4L
& 2.188 & 2.078 & \textbf{2.239} \\

\midrule

Combined
& 11.773 & 11.462 & \textbf{13.118} \\

\bottomrule
\end{tabular}
\end{table}

These projections highlight the substantial
statistical potential of the HL-LHC for the
observation and subsequent study of
$t\bar{t}W^{+}W^{-}$ production.
The projected significances should, however,
be interpreted within the assumptions of
the extrapolation.
A realistic assessment of the achievable
experimental sensitivity requires dedicated
simulation of the HL-LHC detector and pileup
conditions, together with a source-specific
treatment of systematic uncertainties
affecting both signal and background
predictions.

\section{Conclusions}
\label{sec:conclusion}

The discovery potential of the rare Standard Model
$t\bar{t}W^{+}W^{-}$ production process at the LHC
has been investigated in same-sign dilepton (SS2L),
trilepton (3L), and four-lepton (4L) final states,
using dedicated simulated samples for Run~2 and
Run~3 proton-proton collisions at center-of-mass
energies of 13 and 13.6~TeV, respectively.
Based on studies of the signal kinematics, decay
topology, and background composition, six signal
regions have been defined using reconstructed
object multiplicities and channel-specific
kinematic selections.
The background modeling includes prompt-lepton
processes, nonprompt and misidentified lepton
contributions, and electron charge misidentification.
The overlap between signal and background kinematic
distributions motivates the use of multivariate
classification techniques.

To enhance the discovery sensitivity, three
classification approaches have been investigated:
a boosted decision tree (BDT), a deep neural
network (DNN), and a physics-motivated
hierarchical ParticleNet architecture developed
in this work.
Motivated by the characteristic decay topology
and combinatorial structure of the signal,
the proposed architecture integrates physics-informed
object-level graph learning, explicit pairwise
physics observables, hierarchical construction of
hadronic $W$-boson and top-quark hypotheses,
and message passing between composite candidates
and their constituent objects within a unified
learning framework.
By retaining multiple competing resonance hypotheses
and aggregating information across different
hierarchical levels, the architecture exploits
both object-level and resonance-level correlations
for event-level signal--background discrimination.

The hierarchical ParticleNet achieves the highest
expected significance among the classifiers considered
across all three channels and both data-taking periods.
Combining the Run~2 and Run~3 analyses, corresponding
to a total integrated luminosity of
$493~\mathrm{fb}^{-1}$, yields a statistical-only expected discovery
significance of $4.73\sigma$, close to the
conventional $5\sigma$ discovery threshold.
This represents relative improvements of approximately
11.5\% and 14.5\% over the BDT and DNN, respectively.
Under statistical-only assumptions, the improvement
over the BDT is equivalent to an increase of
approximately 24\% in integrated luminosity,
assuming the same relative luminosity scaling
for both data-taking periods.
The SS2L channel provides the dominant contribution
to the overall sensitivity, with complementary
contributions from the 3L and 4L channels.

The impact of background-normalization uncertainties
has been investigated for the combined Run~2 signal
regions under four alternative nuisance-parameter
correlation configurations.
While finite Monte Carlo statistical uncertainties
have a small and comparable impact on all three
classifiers, the hierarchical ParticleNet exhibits
a twofold advantage: higher statistical-only
expected significance and greater significance
retention under background-normalization uncertainties.
The combination of these two effects further enhances
its relative sensitivity advantage.
For an assumed relative background-normalization
uncertainty of 20\%, the improvement in expected
significance increases to approximately 20--25\%
over the BDT and 26--33\% over the DNN, depending
on the correlation configuration.

The discovery prospects at the High-Luminosity
LHC (HL-LHC) have been investigated by extrapolating
the Run~2 classifier-output distributions to
$\sqrt{s}=14~\mathrm{TeV}$ and an integrated
luminosity of $3~\mathrm{ab}^{-1}$.
The projected combined statistical-only expected
significance reaches approximately $13.1\sigma$
for the hierarchical ParticleNet, highlighting
the substantial statistical potential of the
HL-LHC for the observation and subsequent study
of $t\bar{t}W^{+}W^{-}$ production under the
adopted extrapolation assumptions.

The results demonstrate the potential of
physics-motivated hierarchical event representations
for enhancing the sensitivity to rare Standard
Model processes. The proposed architecture may also be applicable
to other production processes at the LHC involving
complex decay topologies and combinatorial
ambiguities in event reconstruction.
Although a realistic assessment of the achievable
experimental sensitivity requires detailed detector
simulation and a comprehensive treatment of
systematic uncertainties, the present study
provides a basis for future experimental
investigations of $t\bar{t}W^{+}W^{-}$ production
at the LHC.

\end{document}